\documentclass[pra,twocolumn]{revtex4}

\usepackage{graphicx}
\usepackage{amsfonts,amsmath,amssymb}
\usepackage{float}
\usepackage{bm,dsfont}
\usepackage{color}
\usepackage{bbm}
\usepackage{longtable}
\usepackage{lscape}
\usepackage{listings}
\usepackage{mathtools}
\usepackage{hyperref}

\newcommand{\Tr}{\operatorname{Tr}}
\newcommand{\argmin}{\operatorname*{arg\,min}}
\newcommand{\clip}{\operatorname{clip}}

\newcommand{\bra}[1]{\langle #1|}

\newcommand{\ket}[1]{|#1 \rangle}

\newcommand{\braket}[2]{\langle #1|#2 \rangle}

\newcommand{\ev}[2]{\left\langle#2\middle|#1\middle|#2\right\rangle}

\newcommand{\abs}[1]{\left|#1\right|}

\renewcommand{\Im}{\operatorname{Im}}

\begin{document}
\title{Pontryagin-based time-optimal generation of chiral $W$ states for $XX$-coupled qubits with a single local $Z$ control}

\author{Vladimir M. Stojanovi\'c}
\affiliation{Institut f\"{u}r Angewandte Physik, Technical
University of Darmstadt, D-64289 Darmstadt, Germany}

\date{\today}

\begin{abstract}
Chiral $W$ states are genuinely entangled three-qubit states carrying nontrivial relative phases that break time-reversal and parity symmetries; they possess projective $A_{3}$ permutation symmetry and can be used in noiseless-subsystem encoding. The time-optimal generation of these states in linear qubit arrays with always-on, nearest-neighbor $XX$ coupling is explored here, assuming that a time-dependent control field $B(t)$ acts in the $z$ direction on a single end qubit. According to Lie-algebraic criteria, such arrays are controllable on the single-excitation subspace, ensuring exact reachability between any Hamming-weight-$1$ initial and final states. Exploiting this property, the dynamical generation of a chiral $W$ state from a Hamming-weight-$1$ product state in the shortest possible time is formulated as a low-dimensional quantum optimal control problem and solved via a semi-analytical approach based on the Pontryagin maximum principle, explicitly accounting for the fact that the target state is an eigenstate of the three-qubit scalar chirality operator. The problem is investigated first under a conventional bound $B_{\mathrm{max}}$ on the control-field amplitude, and subsequently under joint amplitude and slew-rate ($S_{\mathrm{max}}$) constraints. While amplitude-constrained optimal pulses exhibit a bang--singular--bang structure, joint constraints yield four distinct dynamical regimes---singular-dominated, bang--bang, mixed trapezoidal, and slew-limited triangular---mapped out in a detailed phase diagram alongside the corresponding geodesic efficiencies and quantum speed limits. Furthermore, an exact antiunitary sublattice symmetry ensures identical minimal preparation times for both chiral $W$ states, which are $13\%$--$18\%$ shorter than for the conventional $W$ state, while enforcing vanishing boundary control fields incurs a modest increase in the preparation time.
\end{abstract}

\maketitle
\section{Introduction}
Spurred by the development of quantum technologies, recent years have seen a surge of interest in quantum-state engineering~\cite{Das+:15,Li+Song:15,
 Kang+:16,Kang+SciRep:16,
 StojanovicPRL:20,
Peng+:21,StojanovicPRA:21,Cole+:21,
Haase++:22, 
Zheng++:22,Zhang+:23,Zhang++:23,
Song+:17,Erhard+:18,Macri+:18,Dhand+:18,Qiao+:22,Feng+:22,Haase+:21,Nauth+Stojanovic:22,
Stojanovic+Nauth:22,Shao+:23,Zhao+:24,Chen+:23,Hauck+:21,
Hauck+Stojanovic:22,
Hauck+Stojanovic:26, Opatrny+:16, Wang+Terhal:21, Stojanovic+Nauth:23, Evangelakos+:25,
Zhang+Jing:26,Stojanovic+:26,Vu+:26,Vu++:26,Nguyen+:26}. 
In particular, prompted chiefly by their demonstrated usefulness in quantum information-processing tasks~\cite{NielsenChuangBook}, numerous proposals have been made for the robust generation of highly entangled multiqubit states of   $W$~\cite{Das+:15,Li+Song:15,Kang+:16,Kang+SciRep:16,StojanovicPRL:20,Peng+:21,StojanovicPRA:21,Cole+:21,Haase++:22,Zheng++:22,Zhang+:23,Zhang++:23}, Greenberger-Horne-Zeilinger (GHZ)~\cite{Song+:17,Erhard+:18,
Macri+:18,Dhand+:18,Qiao+:22,Feng+:22,Haase+:21,Nauth+Stojanovic:22,Stojanovic+Nauth:22,Shao+:23,Zhao+:24}, and Dicke ~\cite{Opatrny+:16,
Wang+Terhal:21,Chen+:23,
Stojanovic+Nauth:23, Evangelakos+:25,
Zhang+Jing:26,
Stojanovic+:26,Vu+:26,
Vu++:26,Nguyen+:26} types in diverse physical platforms for quantum computing (QC), such as trapped ions, neutral atoms, and superconducting qubits. Each platform is characterized by its underlying type of qubit--qubit interaction [Ising, $XY$, Heisenberg, etc.], which can be of a nearest-neighbor- or collective (in the extreme case, 
all-to-all) nature. This, in turn, determines the level of difficulty of realizing various entangled multiqubit states~\cite{Stojanovic+Nauth:22}). To speed up realizations of different entangled 
states---sometimes down to 
the quantum speed limit~\cite{Deffner+Campbell:17}---time-dependent control fields are often employed, typically in conjunction with methods of quantum optimal 
control (QOC)~\cite{Ansel+:24,Duncan+:25}.

Much like the GHZ and higher-excitation Dicke states, the $N$-qubit $W$ state---an equal-weight superposition of all 
single-excitation (Hamming-weight-$1$) product states---is invariant under qubit permutation
(i.e., $S_N$-invariant, where $S_N$
stands for the permutation group).
All such states with full $S_N$ symmetry reside in an 
$(N+1)$-dimensional subspace (known as the symmetric sector or the Dicke manifold) of the full $2^N$-dimensional Hilbert space $(\mathbbm{C}^2)^{\otimes N}$~\cite{Stojanovic+Nauth:23}. Furthermore, quantum information research has uncovered generalized $W$ states lacking full $S_N$
symmetry---for instance, {\em twisted $W$ states}~\cite{Haase++:22}. Defined for qubit arrays with discrete translational symmetry, twisted $W$ states are naturally parametrized by the quasimomentum quantum number and feature linear Bloch phases across the 
constituent product states.

{\em Chiral $W$ states} are the single-excitation eigenstates of the three-qubit scalar chirality operator corresponding to the eigenvalues $\pm 1$; they can be shown to be equivalent (up to irrelevant global phases) to twisted $W$ states with quasimomenta $\pm 2\pi/3$. The chiral $W$ states $\ket{W_+}$ 
and $\ket{W_-}$, which possess projective $A_3$ permutation symmetry~\cite{Stojanovic:26}, 
are genuinely tripartite-entangled~\cite{Steinberg+Guehne:24,
Denker+:25}, featuring nontrivial relative-phase windings that 
break both time-reversal and parity symmetries. These states can be utilized to implement passive error avoidance via noiseless-subsystem encoding~\cite{Knill+:00}. This logical-qubit encoding scheme, which is inherently immune to collective noise, represents a three-qubit generalization of the decoherence-free subspace paradigm~\cite{Lidar+:98}.

Despite their conceptual and practical importance, only a handful of schemes have heretofore been proposed for the experimental realization of chiral $W$ states in the existing physical platforms for QC.
One of those schemes entails a dissipative preparation of such states with trapped ions, based on a Mølmer–Sørensen type interaction mediated by a collective motional mode ~\cite{Cole+:21}. Another scheme, which aimed at the realization of such states with ground-Rydberg ($g-r$) type neutral-atom qubits subject to several external laser fields, was proposed by the present author and collaborators~\cite{Haase++:22}.

In this paper, the time-optimal generation of three-qubit chiral $W$ states is investigated for an open linear qubit array with nearest-neighbor $XX$ coupling and a time-dependent control field $B(t)$ acting in the $z$ direction on a single end qubit. This interaction model is motivated by the ubiquity of $XX$ couplings across quantum-computing platforms, notably superconducting qubits~\cite{StojanovicToffoli:12,Stojanovic+:14,Stojanovic+Salom:19,Nauth+Stojanovic:23} and trapped ions~\cite{Richerme+:14,Kyprianidis+:24}. Furthermore, a single local $Z$ control represents the minimal resource required for chiral $W$-state preparation in such an array: according to Lie-algebraic criteria, the system is controllable on the single-excitation subspace (to which $W$-type states belong)~\cite{Stojanovic+:26}. Consequently, a finite-time control field $B(t)$ is guaranteed to exist that steers any Hamming-weight-$1$ initial state---such as the product state $\ket{100}$---to the target chiral $W$ state at $t=T$.

While subspace controllability guarantees reachability of the chiral $W$ state from $\ket{100}$, it does not determine the control profile that achieves this transfer in the shortest possible time. Because the single-excitation subspace of a three-qubit array is three-dimensional, the resulting QOC problem is addressed here semi-analytically using the Pontryagin maximum principle (PMP)~\cite{Pontryagin+:62}---a cornerstone of geometric optimal control theory~\cite{Schaettler+Ledzewicz:12}---while explicitly exploiting the fact that the target state is an eigenstate of the three-qubit scalar chirality operator.

The PMP provides the fundamental necessary conditions for optimality~\cite{Pontryagin+:62}, mapping the control problem onto a generalized pseudo-Hamiltonian system in which the optimal control is determined via a local maximization condition~\cite{Bryson+Ho:75,Schaettler+Ledzewicz:12}. Within QOC, this framework reformulates state steering as a geometric problem on a state manifold augmented by a costate manifold~\cite{Boscain+:21}, and has proven highly versatile for deriving time- and energy-optimal quantum protocols~\cite{Boscain+Mason:06,VanDamme+:14,Ji+:18,Lin+:20,Lewalle+Whaley:23,Dionis+Sugny:23,Evangelakos+:23,Evangelakos+:24,Fresse-Colson+:25,Lin+:25,Dong+:26,Astolfi+:26}. In low dimensions, the resulting equations possess sufficient symmetry and conserved structure to admit semi-analytical solutions.

Two control scenarios are investigated here. First, the conventional QOC formulation with a strict bound $B_{\mathrm{max}}$ on the control-field amplitude is considered. Second, an additional bound $S_{\mathrm{max}}$ on the rate of change of the control field (slew rate) is incorporated---a constraint vital for experimental implementation yet rarely addressed in QOC formulations. It is in this sense that the present work fills a key gap 
in the literature.

This study demonstrates that amplitude-constrained optimal pulses exhibit a bang--singular--bang structure, whereas imposing joint amplitude and slew-rate bounds yields four distinct dynamical regimes, mapped out via a detailed phase diagram in the $B_{\mathrm{max}}$--$S_{\mathrm{max}}$ plane. Across these regimes, the minimal preparation times are compared against the Fubini-Study quantum speed limit~\cite{Deffner+Campbell:17} and the intrinsic timescales of chirality generation. In addition, an exact antiunitary sublattice symmetry is shown to equate the minimal preparation times of both chiral $W$ states---which outperform the conventional symmetric $W$ state by $13\%$--$18\%$---while the timing overhead of imposing vanishing endpoint controls [$B(0) = B(T) = 0$] is explicitly quantified.

The remainder of this paper is organized as follows. The definition and symmetry properties of chiral $W$ states are presented in Sec.~\ref{ChiralW}. Qubit arrays with nearest-neighbor $XX$ coupling and a single local $Z$ control are introduced in Sec.~\ref{SystemHamiltCtrl}, emphasizing their subspace controllability. In Sec.~\ref{ChiralWstatePrep}, chiral $W$-state preparation is formulated as a time-optimal state-control problem, whose PMP-based solutions under both control scenarios are derived in Sec.~\ref{PMPsolutions}. The numerical results and physical implications are discussed in Sec.~\ref{ResDisc}, and the principal findings of this paper are summarized in Sec.~\ref{SummConcl}. In addition, analytical quantum-speed-limit bounds derived from the dynamical equation for scalar chirality generation are presented in Appendix~\ref{QSLchirality}.

\section{Chiral $W$ states: Definition and symmetry properties} \label{ChiralW}
As a starting point, the definition and symmetry properties of chiral $W$ states are presented here. These states are first defined as single-excitation eigenstates of the scalar three-qubit chirality operator---an operator characterized by the discrete cyclic $\mathbb{Z}_{3}$ permutation 
symmetry in the single-excitation sector---and shown to be special cases of twisted $W$ states (Sec.~\ref{ChiralityOper}).
Their projective symmetry 
under the alternating group $A_3$, as well as their local unitary equivalence, is then discussed
(Sec.~\ref{SymmLUequiv}).
\subsection{Three-qubit scalar chirality operator and chiral $W$ states as its eigenstates} \label{ChiralityOper}
Chiral $W$ states are most naturally defined as eigenstates of the normalized three-qubit (scalar) {\em chirality} operator (originally introduce for a system 
of three spin-$1/2$ particles~\cite{Wen+:89}). 
This Hermitian operator is given by the scalar triple product of the pseudospin-$1/2$ operators 
$\mathbf{S}_n =\bm{\sigma}_n/2$ (with units chosen such that $\hbar=1$ throughout)
of the three qubits ($n=1,2,3$)
[note that here $\bm{\sigma}_n = (\sigma^{x}_n,\sigma^{y}_n, \sigma^{z}_n)^{\mathsf T}\equiv (X_n, Y_n, Z_n)^{\mathsf T}$ 
is the vector of the Pauli operators of qubit $n$]:
\begin{equation} \label{ChiralityOper1}
\chi = \frac{4}{\sqrt{3}}\:
\mathbf{S}_1\cdot(\mathbf{S}_2\times \mathbf{S}_3)  \:.
\end{equation}
Expanding the scalar triple product explicitly allows the last expression for the chirality operator to be recast as
\begin{equation} \label{ChiralityOper2}
\chi = \frac{1}{2\sqrt{3}}\sum_{\alpha,\beta,\gamma}
\epsilon_{\alpha\beta\gamma}\:\sigma_{1}^{\alpha}
\sigma_{2}^{\beta}\sigma_{3}^{\gamma} \:,
\end{equation}
where the indices $\alpha$, $\beta$, and $\gamma$ run over $x$, $y$, and $z$; in the last equation 
$\epsilon_{\alpha\beta\gamma}$ is the totally antisymmetric Levi-Civita symbol defined in terms of indices $\alpha$, $\beta$, and $\gamma$.

The chirality operator conserves the total excitation number (i.e., the Hamming weight) as it commutes with the $z$ component of 
the total pseudospin. To determine the eigenvalues and eigenstates of $\chi$, it is useful to first note that in the reordered 
three-qubit computational basis 
$\{|000\rangle,  |001\rangle, |010\rangle, 
|100\rangle, |110\rangle, |101\rangle, |011\rangle,
|111\rangle\}$ this operator takes a block-diagonal 
form dictated by the excitation-number conservation:
\begin{equation}\label{chidecomp}
\chi \:\rightarrow\: 0\oplus \mathcal{X}
\oplus\mathcal{X} \oplus 0 \:.
\end{equation}
Here, the $3\times 3$ Hermitian submatrix $\mathcal{X}$, which represents the chirality operator in the single-excitation and two-excitation sectors, has the form
\begin{equation}\label{matrixP}
\mathcal{X} = \frac{i}{\sqrt{3}}
 \begin{pmatrix}
0 & -1 & 1 \\ 
1 & 0 & -1 \\ 
-1 & 1 & 0
\end{pmatrix}\:.
\end{equation}
From the structure of Eq.~\eqref{chidecomp} and the fact that $0,\pm 1$ are the eigenvalues of $\mathcal{X}$, it follows 
immediately that the chirality operator has the same eigenvalues, with the respective degeneracies being equal to 
$4$, $2$, and $2$. The corresponding eigenstates $|\zeta_{as}\rangle$ of 
$\chi$, which form a basis of the three-qubit 
Hilbert space 
$(\mathbbm{C}^2)^{\otimes 3}$, are given by~\cite{Haase++:22}
\begin{equation} \label{Wlike}  \begin{aligned}
|\zeta_{00}\rangle &= |000\rangle  \:,  \\
|\zeta_{10}\rangle &= (|100\rangle + |010\rangle +|001\rangle)/\sqrt{3}\:,  \\
|\zeta_{1+}\rangle &= (\omega^{*}|100\rangle + |010\rangle +\omega|001\rangle)/\sqrt{3}\:,  \\
|\zeta_{1-}\rangle &= (\omega|100\rangle + |010\rangle +\omega^{*}|001\rangle)/\sqrt{3}\:, \\
|\zeta_{20}\rangle &= (|011\rangle + |101\rangle +
|110\rangle)/\sqrt{3}\:, \\
|\zeta_{2+}\rangle &= (\omega^{*}|011\rangle + |101\rangle +\omega|110\rangle)/\sqrt{3}\:, \\
|\zeta_{2-}\rangle &= (\omega
|011\rangle + |101\rangle +\omega^{*}|110\rangle)/\sqrt{3}\:, \\
|\zeta_{30}\rangle &= |111\rangle , 
\end{aligned} 
\end{equation}
where $\omega\equiv\exp(2\pi i/3)$ is a primitive cube root of unity. Here $a=0,\ldots,3$ labels the number of qubits 
in the $|1\rangle$ state (i.e., the Hamming weight corresponding to the given eigenstate of $\chi$), while $s = 0, \pm$ 
specifies the eigenvalue (where 
$\pm$ constitutes a
shorthand for $\pm 1$). 

\begin{figure}[b!]
\includegraphics[width=0.95\columnwidth]{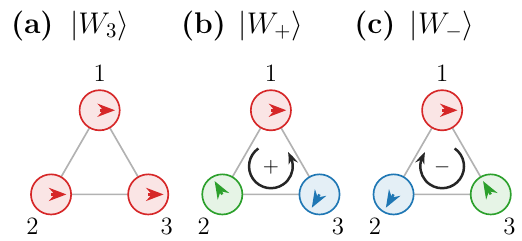}
\caption{\label{fig:TriangPhaseClock}Triangular phase-clock schematic of the three single-excitation eigenstates of $\mathcal{X}$. Qubits $1$, $2$, and $3$ sit at the vertices of an equilateral triangle, with internal arrows (and colors) denoting the local complex phases $\arg(c_n)$ of the corresponding 
Hamming-weight-$1$ computational basis states 
$\ket{100}$, $\ket{010}$, and $\ket{001}$: (a) uniform phase alignment for the symmetric state $\ket{W_3}$, and (b), (c) opposite circular phase windings 
for the chiral eigenstates $\ket{W_+}$ and $\ket{W_-}$, respectively, as indicated by the central circulation arrows.}
\end{figure}

Among the eight eigenstates in Eq.~\eqref{Wlike} there are three $W$ states 
($a = 1$)---the conventional
$W$ state $|\zeta_{10}\rangle \equiv |W_3\rangle$ and two {\em chiral} $W$ states 
$|\zeta_{1+}\rangle\equiv |W_{+}\rangle$ and $|\zeta_{1-}\rangle\equiv |W_{-}\rangle$. These states are all mutually orthogonal as they belong to three different eigensubspaces 
of the operator $\chi$ 
[Eq.~\eqref{ChiralityOper2}].
The exact form of these states is dictated by the symmetry properties of the matrix $\mathcal{X}$ [see Eq.~\eqref{matrixP}], whose exact spectral decomposition
reads
\begin{equation}\label{SpectDecompP}
\mathcal{X} = \ket{W_+}\bra{W_+}- \ket{W_-}\bra{W_-} .
\end{equation}
Namely, in addition to being Hermitian, this matrix is also circulant~\cite{DavisBOOK:94}; therefore, its structure directly reflects 
the discrete cyclic 
$\mathbb{Z}_3$ permutation symmetry (which consists of $\{0, 1, 2\}$ under addition modulo $3$) of the three-qubit system~\cite{ZeeBOOK:16}. It is worth noting that any $3\times 3$ Hermitian circulant matrix $\mathcal{C}$ takes the form
\begin{equation}
\mathcal{C} = \begin{pmatrix}
c_0 & c_1 & c_1^* \\
c_1^* & c_0 & c_1 \\
c_1 & c_1^* & c_0
\end{pmatrix},
\end{equation}
with $c_0 \in \mathbb{R}$ and $c_1 \in \mathbb{C}
$~\cite{DavisBOOK:94}, which commutes with the unitary cyclic shift operator $\mathcal{S}$ ($\mathcal{S}^3 = \mathbbm{1}_3$) acting via $\mathcal{S}\ket{100} = \ket{010}$, $\mathcal{S}\ket{010} = \ket{001}$, and $\mathcal{S}\ket{001} = \ket{100}$. Consequently, any such matrix $\mathcal{C}$ (and in particular $\mathcal{X}$) shares a common eigenbasis with $\mathcal{S}$, given for $m \in \{0, 1, 2\}$ by the discrete Fourier transform modes (independent of the specific parameters $c_0$ and $c_1$)~\cite{DavisBOOK:94}
\begin{equation}\label{Eqphi_m}
\ket{\phi_m} = \frac{1}{\sqrt{3}}\left( \ket{100} + \omega^m \ket{010} + \omega^{2m} \ket{001} \right).
\end{equation}
These last three states transform according to the one-dimensional irreducible representations of the  cyclic (Abelian)
group $\mathbb{Z}_3$, satisfying $\mathcal{S}\ket{\phi_m} = \omega^{-m} \ket{\phi_m}$, with corresponding real eigenvalues of $\mathcal{C}$ 
given by~\cite{DavisBOOK:94, ZeeBOOK:16}
\begin{equation}
\lambda_m = c_0 + 2\operatorname{Re}\!\left(c_1 \omega^{m}\right).
\end{equation}
In the special case of the matrix $\mathcal{X}$, these relations yield $\ket{\phi_0} \equiv \ket{W_3}$, $\ket{\phi_1} \equiv \ket{W_+}$, and $\ket{\phi_2} \equiv \ket{W_-}$ (up to global phases), with the respective eigenvalues $\lambda_0 = 0$, $\lambda_1 = 1$, and $\lambda_2 = -1$; this is 
consistent with the spectral decomposition in Eq.~\eqref{SpectDecompP}. The 
phase winding of the chiral 
states $\ket{W_+}$ and $\ket{W_-}$,
in contrast to their phase-uniform
counterpart $\ket{W_3}$, is illustrated 
in Fig.~\ref{fig:TriangPhaseClock}.

\begin{figure}[t!]
\includegraphics[width=0.95\columnwidth]{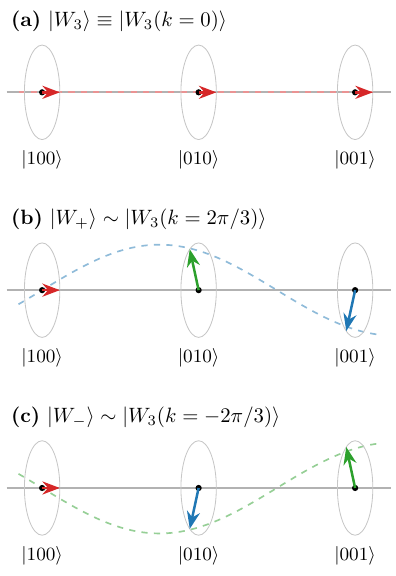}
\caption{\label{fig:PhaseWindChiral}Helical phase-winding representation of the three single-excitation eigenstates of $\mathcal{X}$, illustrating their correspondence (up to a global phase) with 
three-qubit twisted $W$ states $\ket{W_3(k)}$. Each vector indicates the local complex phase factor associated with the computational basis state $\ket{100}$, $\ket{010}$, or $\ket{001}$ labeled below the corresponding circle: (a) uniform phase alignment for $\ket{W_3} \equiv \ket{W_3(k=0)}$, (b) right-handed phase winding for $\ket{W_+} \sim \ket{W_3(k=2\pi/3)}$, and (c) left-handed phase winding for 
$\ket{W_-} \sim \ket{W_3(k=-2\pi/3)}$.}
\end{figure}

Having explained the exact structure of the two chiral $W$ states $|W_{\pm}\rangle$, 
it is insightful to also establish their connection with twisted three-qubit $W$ states~\cite{Haase++:22}.
To this end, it is worth recalling that in the general case of a one-dimensional array of $N$ qubits with discrete translational symmetry a twisted $W$ state is defined as
\begin{equation}\label{defTwistW}
\ket{W_N(k)} = \frac{1}{\sqrt{N}} \sum_{n=1}^{N} e^{i k n} \ket{0 \dots 1_n \dots 0},
\end{equation}
where $k\in (-\pi,\pi]$ 
is the quasimomentum (expressed in units of the inverse array period) and 
$\ket{0 \dots 1_n \dots 0}$ denotes the single-excitation state with the $n$-th qubit in the state $\ket{1}$ and all others in $\ket{0}$. In the three-qubit case ($N=3$), the general expression in Eq.~\eqref{defTwistW} becomes 
\begin{equation}
\ket{W_3(k)} = \frac{e^{ik}}{\sqrt{3}}\:(\ket{100} + e^{ik}\ket{010}+e^{2ik}
\ket{001}) .
\end{equation}
By comparing this last expression with Eq.~\eqref{Eqphi_m}, it is straightforward to verify that the three eigenstates $\ket{\phi_m}$ ($m = 0, 1, 2$) in Eq.~\eqref{Eqphi_m} coincide---up to an overall phase factor $e^{ik}$---with the three-qubit twisted $W$ states $\ket{W_3(k)}$ associated with quasimomenta $k = 0$, $2\pi/3$, and $-2\pi/3$ (modulo $2\pi$), respectively: the $\mathbb{Z}_3$-invariant $m=0$ mode corresponds to the symmetric three-qubit $W$ state $\ket{W_3} \equiv \ket{W_3(k=0)}$, whereas the $m=1$ ($k = 2\pi/3$) and $m=2$ ($k = -2\pi/3$) modes acquire nontrivial phases $\omega^{\mp 1}$ under cyclic permutation and form the chiral pair 
$\ket{W_\pm} \equiv \ket{W_3(k=\pm 2\pi/3)}$.
To summarize, while the state 
$|W_{3}\rangle$ is identical to $|W_{3}(k=0)\rangle$,
the chiral $W$ states 
$|W_{+}\rangle$ and $|W_{-}\rangle$ are equivalent---up to irrelevant global 
phases---to the twisted $W$ states $|W_3(k)\rangle$ 
corresponding to the quasimomenta $k=2\pi/3$
and $-2\pi/3$, respectively. This equivalence is illustrated schematically, using a helical phase-winding representation, in Fig.~\ref{fig:PhaseWindChiral}.

\subsection{Projective $A_3$ symmetry and local unitary equivalence of the states $\ket{W_+}$ and 
$\ket{W_-}$} \label{SymmLUequiv}
While the two chiral $W$ 
states---i.e., $|\zeta_{1+}\rangle\equiv\ket{W_+}$ and $|\zeta_{1-}\rangle\equiv\ket{W_-}$ [Eq.~\eqref{Wlike}]---are not fully permutationally ($S_3$) invariant, they are $A_3$-invariant up to a global phase
(rather than being strictly invariant), where $A_N$ is the alternating group---the subgroup of even permutations in $S_N$ (those that can be expressed as a product of an even number of transpositions). In other words, $A_3$ represents the projective symmetry group of those states.
It should be noted, that the group $A_3$ is isomorphic with the cyclic group $\mathbb{Z}_3$
(sometimes denoted by $C_3$), because every group of prime order $p$ (here $p = 3$) is cyclic and isomorphic to 
$\mathbb{Z}_p$; although isomorphic as abstract groups,  $\mathbb{Z}_3$ and $A_3$ act differently when represented 
on qubits.

It is already known that an arbitrary three-qubit state $|\psi\rangle$ that is $A_3$-invariant but not $S_3$-invariant can be written---up to a global phase 
factor---in the form of a linear combination $\mu_1  
|\zeta_{1+}\rangle + \mu_2|\zeta_{2+}\rangle$ [recall Eq.~\eqref{Wlike}], or its complex conjugate, where $\mu_1$ and $\mu_2$ are complex numbers satisfying $|\mu_1|^2+|\mu_2|^2 = 1$~\cite{Stojanovic:26}. It should be noted here that $\ket{W_{+}}$ and $\ket{W_-}$ belong to this broader class of states and are related through complex conjugation in the computational basis---i.e.,
$\ket{W_{-}}=\ket{W_+}^{*}$. Thus, they correspond to the special case $\mu_1=1$ and $\mu_2=0$ of the above representation and its complex conjugate. 

Chiral $W$ states can also be characterized through the lens of local unitary (LU) equivalence. Two pure multipartite states belong to the same LU equivalence class whenever one can be mapped onto the other via independent single-qubit unitary transformations, i.e., local changes of basis. For three-qubit systems, states $\ket{\psi}$ and $\ket{\phi}$  are LU equivalent if there exist unitaries $U_1, U_2, U_3 \in \mathrm{U}(2)$ acting on qubits n = 1, 2, 3 such that $\ket{\phi}=(U_{1}\otimes U_{2}\otimes U_{3})\ket{\psi}$. Consequently, LU-equivalent states exhibit identical entanglement properties, sharing the same bipartite Schmidt spectra across all cuts, the same three-tangle, and equal values for all polynomial LU invariants~\cite{Acin+:00,Kraus:10PRL,Kraus:10PRA}. Because $\ket{W_{3}}$, $\ket{W_{+}}$, and $\ket{W_{-}}$ differ solely by local relative phases, all three reside within the same LU class: explicitly, $\ket{W_{3}}=(\mathcal{V}\otimes I\otimes \mathcal{V}^{\dag })\ket{W_{+}}$ and $\ket{W_{-}}=(\mathcal{V}^{\dag }\otimes I\otimes \mathcal{V})\ket{W_{+}}$, with the single-qubit diagonal phase gate $\mathcal{V} = \mathrm{diag}(1, \omega)$. Nevertheless, these three states remain strictly inequivalent under uniform single-qubit rotations of the form $U^{\otimes 3}$~\cite{Stojanovic:26}, because site-independent local operations cannot alter their scalar chirality.

\section{Subspace controllability of $XX$-coupled qubit arrays} \label{SystemHamiltCtrl}
Before turning to the  generation of chiral 
(three-qubit) $W$ states 
(see Sec.~\ref{ChiralWstatePrep} below), a broader class of systems to which the system under consideration belongs is introduced, with emphasis on their controllability properties.

The class of systems to be discussed is that of linear arrays of qubits coupled through nearest neighbor $XX$ (flip-flop) interaction (i.e., the isotropic $XY$ interaction), in which one of the qubits---more precisely, the one enumerated  by $n=n_c$---is acted upon by a time-dependent control field 
in the $z$ direction (for a pictorial illustration of the special case $n_c=1$ of such systems, see Fig.~\ref{fig:XXchainControl} below). Consequently, the total system Hamiltonian $H(t)$ is given by the sum of the $XX$-interaction (drift) part $H_{XX}$ and the Zeeman-type local-control part $H_C(t)$. 
In other words, $H(t)=H_{XX}+H_C(t)$, where 
\begin{eqnarray}
H_{XX} &=& J\sum_{n=1}^{N-1}(X_n X_{n+1}+Y_n Y_{n+1}) \:, \nonumber \\
H_C(t) &=& B(t)Z_{n_c} \:, \label{TotalHamiltonian}
\end{eqnarray}
with $J$ being the $XX$-coupling strength and $B(t)$ the external 
time-dependent control field.

\begin{figure}[b!]
\includegraphics[width=0.9\columnwidth]{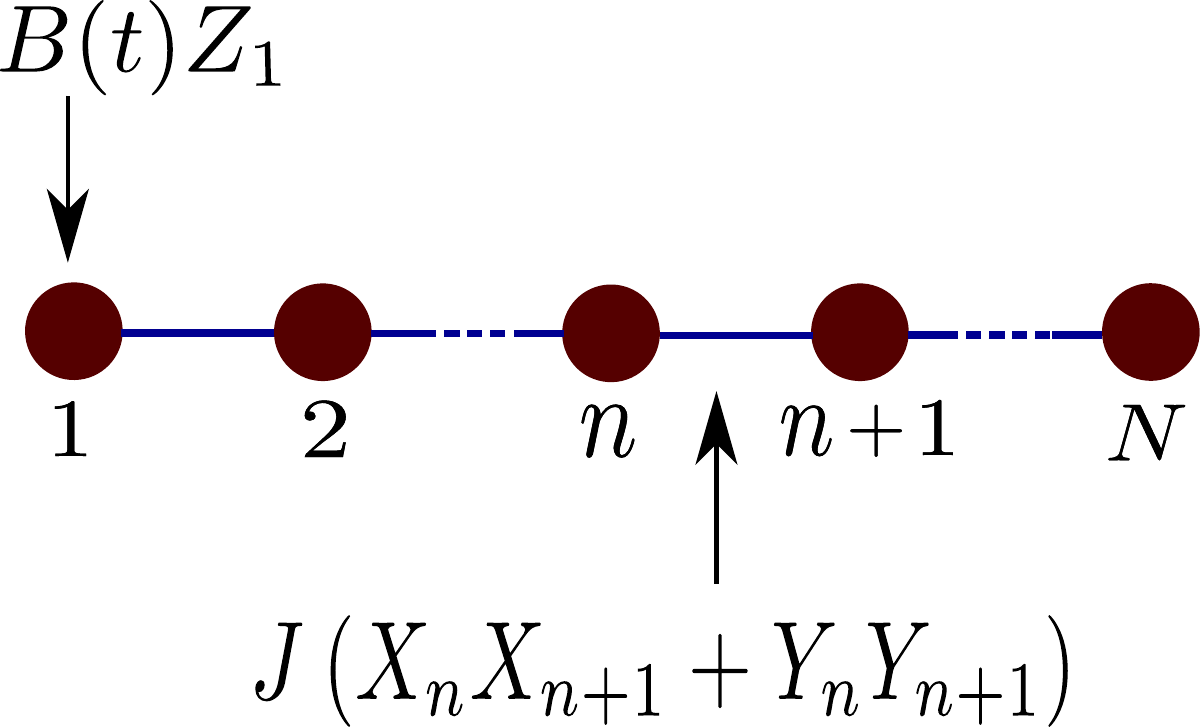}
\caption{\label{fig:XXchainControl}Schematic illustration of a linear $N$-qubit array with nearest-neighbor $XX$ coupling of strength $J$, in which the first qubit is acted upon by a time-dependent Zeeman-type control field $B(t)$ in the $z$ direction ($n_c =1$).}
\end{figure}

The Lie-algebraic controllability aspects 
of interacting spin-$1/2$ chains (qubit arrays) were investigated extensively in the past, focusing primarily on the concept of complete controllability~\cite{D'AlessandroBook}. A quantum system described by a drift Hamiltonian $H_d$ and subject to external control captured by the Hamiltonian $H_C(t)$ is completely controllable provided that the dynamics governed by the total Hamiltonian $H(t)=H_d
+H_C(t)$ can give rise to an arbitrary unitary transformation on the Hilbert space of the system, which is tantamount to enabling universal QC. Complete controllability also implies 
state-to-state controllability for an arbitrary choice of the initial and final states on the Hilbert space of the system.

For the purposes of the present work, one important conclusion of the aforementioned  controllability studies was that for complete controllability of a qubit array with $XX$-type interaction it is necessary to have two mutually noncommuting controls acting on every qubit in the array~\cite{Wang++:16}. Therefore, a system described by the Hamiltonians in Eq.~\eqref{TotalHamiltonian} above is
not completely controllable; its corresponding dynamical Lie algebra (DLA)~\cite{D'AlessandroBook} 
$\mathcal{L}_{d}=\textrm{Lie}\{H_{XX}/J,Z_1\}$ is not isomorphic with the full Lie 
algebra $\mathfrak{u}(2^N)$ of skew-Hermitian $2^N\times 2^N$ matrices, nor its counterpart $\mathfrak{su}(2^N)$ involving traceless
skew-Hermitian ones~\cite{PfeiferBOOK:03}, being instead isomorphic with one of their proper Lie subalgebras. Thus, by contrast to its $XXZ$-coupled counterparts---which are completely controllable when acted upon by two noncommuting local controls~\cite{Heule+:10,Heule+:11,Stojanovic:19}---an $XX$ chain is not rendered completely controllable by such a control 
resource.  

In contrast to complete controllability of finite-dimensional quantum systems, subspace controllability refers to the scenario in which the underlying Hilbert space decomposes into invariant subspaces $\mathbb{H} = \bigoplus_{\alpha} \mathbb{H}_{\alpha}$ and, on a given invariant subspace $\mathbb{H}_{\alpha}$ of interest, an arbitrary unitary transformation (up to an overall phase) can be generated using appropriately chosen control functions~\cite{Wang++:16}. Equivalently, the restriction $\mathcal{L}_{\alpha}$ of the DLA $\mathcal{L}$ to the invariant subspace $\mathbb{H}_{\alpha}$ is isomorphic to $\mathfrak{su}(\dim\mathbb{H}_{\alpha})$ [or $\mathfrak{u}(\dim\mathbb{H}_{\alpha})$]~\cite{Albertini+DAlessandro:18,Chen+:20}. This property directly implies pure-state controllability within $\mathbb{H}_{\alpha}$, guaranteeing that any target state in $\mathbb{H}_{\alpha}$ can be reached from any initial state belonging to the same subspace.

A relevant result regarding subspace controllability of spin-$1/2$ chains (qubit arrays) with nearest-neighbor $XX$ interaction has been established~\cite{Wang++:16}. Namely, with a single local control acting in the $z$ direction on one of the end qubits in such an array, the array has the property of subspace controllability, but only on the 
single-excitation subspace~\cite{Wang++:16,Stojanovic+:26}. More specifically yet, it has been proven that for such a $XX$ spin-$1/2$ chain of length $N$
the associated DLA $\mathcal{L}$ is a faithful representation of $\mathfrak{u}(N)$ in
each excitation subspace $\mathbb{H}_a$ ($a = 1,\ldots,N$). In other words, by contrast to 
Heisenberg-coupled (isotropic or $XXZ$ type) spin-$1/2$ chains (qubit arrays) with a single local $Z$ control---where subspace controllability holds on every 
excitation subspace---for their $XX$-coupled counterparts the DLA on each of the excitation subspaces is simply a high-dimensional representation of the DLA on the single-excitation subspace. Therefore, such arrays---in which there is no spin-spin (qubit-qubit) interaction in the direction of the control field---are controllable only on their respective single-excitation subspaces. 

It is important to point 
out that---owing to the
commutation of the total Hamiltonian in Eq.~\eqref{TotalHamiltonian} with the 
$z$ component $\sum_{n=1}^{N}Z_n/2$ of the 
collective spin operator---every subspace spanned by 
states with a fixed excitation number is an invariant subspace for the
dynamics of such nearest-neighbor $XX$-coupled  spin-$1/2$ chains (qubit arrays)~\cite{Wang++:16,Stojanovic+:26}. In particular, 
for the $N$-dimensional 
single-excitation subspace $\mathbb{H}_{a=1}$,
spanned by the states 
$\{\ket{10\ldots 0}, \ket{01\ldots 0},\dots, \ket{00\ldots 1}\}$,
this means that initializing the system in a 
Hamming-weight-$1$ state, say $\ket{10\dots0}$, confines the dynamics to this subspace. Importantly, while each subspace 
$\mathbb{H}_{a}$ with a fixed excitation number 
$a$ ($a = 1,\ldots,
N$) constitutes an invariant subspace, in this 
$XX$-coupling case only the single-excitation subspace has the additional property of being controllable.  This implies that an arbitrary Hamming-weight-$1$ state of a
nearest-neighbor $XX$-coupled qubit arrays with a single local $Z$ control can be reached at a finite time $t=T$ provided that the initial state ($t=0$) is also a Hamming-weight-$1$ state [e.g., the above state 
$\ket{10\dots0}$]. Rephrasing, such an array is 
state-to-state controllable on the $N$-dimensional 
single-excitation subspace.

Similar to the more general $XXZ$ case~\cite{Wang++:16,Stojanovic+:26}, for nearest-neighbor $XX$-coupled spin-$1/2$ chains (qubit arrays) with a single local $Z$ control subspace controllability on the 
single-excitation subspace of 
holds in principle for an arbitrary choice of the actuator qubit. Yet, it should be pointed out that a special case exists 
in which this controllability is partially obstructed due 
to the presence of an additional symmetry (compared to the generic case). Namely, such is the case of odd-length arrays (i.e., odd $N$) in which the center spin (qubit) serves as the actuator [i.e., $n_c =(N+1)/2$]. Such 
an array has a mirror (left-right) reflection symmetry (i.e., {\em parity symmetry}) with respect to the actuator; as a consequence, 
the DLA $\mathcal{L}$ of the array decomposes into symmetry-adapted sectors instead of acting irreducibly on the 
$N$-dimensional single-excitation subspace. Therefore, instead of controllability on this entire subspace, one encounters controllability within smaller, symmetry-adapted sectors of that $N$-dimensional subspace.

\section{Preparation chiral
$W$ states as a quantum-control problem}  \label{ChiralWstatePrep}
In the following, the envisaged deterministic preparation of the chiral $W$ state $\ket{W_{+}}\equiv\ket{\zeta_{1+}}$, starting from the initial ($t=0$) product state $|100\rangle$, is first formulated as a time-optimal quantum 
state-control problem (Sec.~\ref{CtrlProblemStat}). It is then explained that the expectation value of the chirality operator can serve as the figure of merit in this control problem on a par with the target-state fidelity (Sec.~\ref{ChiralFigMerit}). Finally, the geometry of the projective state space inherent 
to this control problem and the corresponding Fubini-Study quantum speed limit are discussed (Sec.~\ref{GeomFubiniStudy}).

\subsection{Hamiltonian and temporal boundary conditions} \label{CtrlProblemStat}
Assuming that three qubits are coupled through nearest-neighbor $XX$ interaction, with a control field acting on the first qubit (as illustrated in Fig.~\ref{fig:XXchainControl}), the total Hamiltonian of the system is a special 
case---with $N=3$ and 
$n_c =1$---of the Hamiltonian 
$H(t)=H_{XX}+H_C(t)$ in Eq.~\eqref{TotalHamiltonian}. In other words, the total Hamiltonian of the system 
to be discussed in the following is given by
\begin{equation} \label{ThreeQubitXX}
H(t) = J\sum_{n=1}^{2}(X_n X_{n+1}+Y_n Y_{n+1}) + B(t)Z_1 \:.
\end{equation}
As a special case of the above general discussion of subspace controllability
for this class of systems
(recall Sec.~\ref{SystemHamiltCtrl}),
in the $N=3$ case subspace controllability holds only if one of the end qubits plays the role of the actuator,
hence $n_c =1$; for $n_c =2$ there is an additional parity symmetry, which obstructs subspace controllability.

Controllability of the envisioned three-qubit system on the 
single-excitation subspace guarantees that time dependent control fields $B(t)$ can be found such that the chiral states 
$\ket{W_{+}}$ and 
$\ket{W_{-}}$ can be realized in a finite time assuming that the system is initialized in the state $\ket{100}$.
The symmetry properties of chiral $W$ states, established in Sec.~\ref{ChiralW}, have immediate consequences for the envisioned state preparation. Because the states $\ket{W_{3}}$, 
$\ket{W_{+}}$, and 
$\ket{W_{-}}$ are inequivalent under symmetric local unitaries $U^{\otimes 3}$ [recall Sec.~\ref{SymmLUequiv}], preparing $\ket{W_{\pm}}$ requires breaking cyclic permutation symmetry; here, this symmetry breaking results naturally from the open boundary conditions of the linear array combined with local $Z$ control acting exclusively on the first qubit. 

The primary objective of the analysis that follows is finding the time-dependence of the control field $B(t)$ (i.e., the control law) such that the dynamics governed by the Hamiltonian $H(t)$ allow the preparation of the state $\ket{W_{\pm}}$ in the shortest possible time starting from the state $|100\rangle$. 

Thus, the state $\ket{\psi(t)}$ of the three-qubit system under consideration has to satisfy the conditions 
\begin{equation}\label{InitFinalStates}
\ket{\psi(t=0)} = |100\rangle \:, \quad \ket{\psi(t=T)} = e^{i\xi_{\pm}}\ket{W_{\pm}} \:,
\end{equation}
where $T$ is the as-yet-unknown state-preparation time and $e^{i\xi_{\pm}}$ an arbitrary global phase. Therefore, this state-preparation problem is a two-point boundary-value problem in time whose upper boundary is not fixed~\cite{Nauth+Stojanovic:22}. In the subsequent analytical and numerical analysis, attention is focused primarily on the target state $\ket{W_+}$, as the corresponding optimal-control protocols and minimum preparation times for $\ket{W_-}$ follow directly from an exact discrete symmetry of the open chain (established in Sec.~\ref{subsec:chiral_w_comparison}, where a direct comparison with the permutationally symmetric state $\ket{W_3}$ is also presented).

As already hinted above, two distinct versions of this last problem are to be discussed in what follows. The first one solely entails a bound on the control-field amplitude;
assuming that the magnitude of the control field is bounded from above, i.e., $|B(t)|\leq B_{\textrm{max}}$, 
the last control problem becomes 
a genuine bounded-control minimum-time problem. 
Another---somewhat more complex but much more practically relevant---version of this problem is the one in which the field's slew rate is also constrained, i.e., $|\dot{B}(t)|\leq S_{\textrm{max}}$ [with free boundary values $B(0)$ and $B(T)$ in the baseline formulation, and vanishing boundary values $B(0)=B(T)=0$ treated as a special case in Sec.~\ref{sec:VanishEndpCtrl}].
 
The problem of generating chiral 
$W$ states in the system under consideration is formulated above as a time-optimal problem of quantum state control, which has two important implications. Firstly, regardless of which constraints are imposed, the natural figure of merit quantifying the realization of a target state is the state fidelity, which in the problem at hand is given by
\begin{equation}\label{StateFidelity}
F_{\pm}(T) =|\langle W_{\pm}\ket{\psi(t=T)}|^2 .
\end{equation} 
Secondly, this bounded-control minimum-time problem formulation justifies the application of the PMP to obtain the optimal controls. Indeed, for time-optimal problems with bounded controls, the PMP is particularly effective because the optimal control fields frequently lie on the boundary of the admissible control set. Furthermore, the low-dimensional nature of this problem renders it amenable to a semi-analytical treatment below.

To facilitate the subsequent analysis
of the state-preparation scheme, the relevant operators should be represented in the basis of the three-dimensional single-excitation sector
of the three-qubit Hilbert space:
\begin{equation}\label{SingleExcBasis}
|1\rangle \equiv |100\rangle\:, 
\:|2\rangle \equiv |010\rangle\:,
\:|3\rangle \equiv |001\rangle .
\end{equation}
In this basis, after dropping the identity part of $Z_1$ [so that the control term reduces to $2B(t)|1\rangle\langle1|$], the restriction of the total Hamiltonian $H(t)$ in Eq.~\eqref{ThreeQubitXX} to the single-excitation subspace $\mathbb{H}_{a=1}$ takes the matrix form
\begin{eqnarray}
\label{MatrixFormHam}
H_{\mathrm{sub}}(t) &\equiv& H_0 + 
B(t)V_1 \nonumber\\ 
&=& 2J\begin{pmatrix}
0 & 1 & 0 \\ 
1 & 0 & 1 \\ 
0 & 1 & 0
\end{pmatrix} + 2B(t)\begin{pmatrix}
1 & 0 & 0 \\ 
0 & 0 & 0 \\ 
0 & 0 & 0
\end{pmatrix} \:.
\end{eqnarray}
Likewise, the chirality operator [see Eq.~\eqref{ChiralityOper2}]---for which it holds that 
$\chi|W_{\pm}\rangle=\pm|W_{\pm}\rangle$---is represented in the same basis by the matrix $\mathcal{X}$ in Eq.~\eqref{matrixP}. For any given time dependence $B(t)$ of the control field, the evolution of the system can in principle be computed by solving the time-dependent 
Schr\"{o}dinger equation (TDSE) for the Hamiltonian 
$H(t)$, with the initial condition $\ket{\psi(t=0)}=|100\rangle$. 

It is pertinent at this point to comment on the choice of units to be used in what follows. Given that natural units
($\hbar=1$) have already been adopted, all the timescales in the problem under consideration will hereafter be expressed in terms of the inverse $XX$-coupling strength $J^{-1}$. All the relevant energy 
scales---including those corresponding to 
the control field $B(t)$
and its amplitude bound $B_{\textrm{max}}$---will be expressed in terms of $J$. Accordingly, the field's slew rate 
$\dot{B}(t)$ and its maximal value $S_{\textrm{max}}$ will be expressed in units of $J^2$.

\subsection{Expectation value of the chirality operator as an alternative figure of merit}
\label{ChiralFigMerit}

Within the single-excitation sector of the three-qubit Hilbert space, the condition $\langle \Psi|\chi|\Psi\rangle = 1$ is equivalent to the statement that the state $|\Psi\rangle$ is---up to a global phase---equal to the state $|W_{+}\rangle$ (recall Sec.~\ref{ChiralityOper}). Therefore, the time-dependent expectation value $\langle\chi\rangle_t \equiv \bra{\psi(t)}\chi\ket{\psi(t)}$ of the chirality operator---where $\ket{\psi(t)}$ is the time-evolved state of the system [cf.\ Eq.~\eqref{InitFinalStates}]---can be used as an alternative figure of merit to the target-state fidelity in Eq.~\eqref{StateFidelity}. As will be discussed in detail below, adopting $\langle\chi\rangle_t$ as the figure of merit also offers distinct technical advantages for solving the optimal control problem numerically within the framework of the PMP (see Sec.~\ref{sec:pmp_numerics}).

An arbitrary normalized state $|\psi\rangle$ in the three-dimensional single-excitation subspace can be parametrized as
\begin{equation}\label{GenStateSingleExc}
|\psi\rangle = \psi_1|1\rangle + \psi_2|2\rangle + \psi_3|3\rangle \quad (\psi_1,\: \psi_2,\:\psi_3 \in \mathbb{C}) \:,
\end{equation}
for which the expectation value of the chirality operator [represented by the matrix $\mathcal{X}$ in Eq.~\eqref{matrixP}] reads
\begin{equation}
\langle\chi\rangle = \bra{\psi}\mathcal{X}\ket{\psi} = \frac{2}{\sqrt{3}}\:\mathrm{Im}(\psi_1^{*}\psi_2 + \psi_2^{*}\psi_3 + \psi_3^{*}\psi_1) \:.
\end{equation}
This expectation value is thus proportional to the sum of three inter-site probability currents. For the target state $|W_{+}\rangle$, one has $\psi_1=\omega^{*}/\sqrt{3}$, $\psi_2=1/\sqrt{3}$, and $\psi_3=\omega/\sqrt{3}$ (with $\omega = e^{i2\pi/3}$), yielding $\langle\chi\rangle= 1$; conversely, for the initial state $|100\rangle$ ($\psi_1=1$, $\psi_2=\psi_3=0$), one finds $\langle\chi\rangle= 0$. Steering the system from $|100\rangle$ to $|W_{+}\rangle$ therefore corresponds to driving $\langle\chi\rangle_t$ from $0$ to $1$. Instead of evaluating the state fidelity $F_{+}(T)$ [Eq.~\eqref{StateFidelity}] directly at $t=T$, one may equivalently define the maximal attainable chirality at time $T$,
\begin{equation}
\chi_{\mathrm{max}}(T) = \max_{B(t)} \:\langle \psi(t=T)|\:\mathcal{X}\:|\psi(t=T)\rangle \:,
\end{equation}
maximized over admissible control fields $B(t)$ subject to $|B(t)|\leq B_{\mathrm{max}}$ (and, in the slew-rate-limited scenario, $|\dot{B}(t)|\leq S_{\mathrm{max}}$). The minimal target-state preparation time is then given by the shortest duration $T$ for which $\chi_{\mathrm{max}}(T)=1$:
\begin{equation}
T_{\mathrm{min}} = \min\:\{T: \chi_{\mathrm{max}}(T)=1 \} \:.
\end{equation}

In the single-excitation subspace, the Heisenberg/Ehrenfest equation governing the time evolution of $\langle\chi\rangle_t$ under the projected Hamiltonian $H_{\mathrm{sub}}(t) = H_0 + B(t)V_1$ [Eq.~\eqref{MatrixFormHam}] takes the form~\cite{SakuraiBOOK:94}
\begin{align}
\frac{d}{dt}\langle\chi\rangle_t &= i \langle [H_{\mathrm{sub}}(t),\mathcal{X}] \rangle \nonumber \\
&= i \langle [H_0,\mathcal{X}] \rangle + iB(t) \langle [V_1,\mathcal{X}] \rangle \:,
\end{align}
where $V_1 = 2|1\rangle\langle 1|$ [Eq.~\eqref{MatrixFormHam}]. Notably, $[H_0,\mathcal{X}]\neq 0$: the open-chain $XX$ drift interaction itself generates chirality even in the absence of an external control field, while $B(t)$ modulates this field-free generation to steer the system toward $\langle\chi\rangle_{T_{\min}} = 1$. By contrast, in a closed three-qubit ring with periodic boundary conditions, the $XX$ drift Hamiltonian commutes with $\mathcal{X}$ and cannot generate chirality on its own.

Finally, this dynamical equation yields closed-form analytical quantum speed limits: in Appendix~\ref{QSLchirality}, an operator-norm inequality~\cite{ReedSimonBOOK:80} is used to derive explicit lower bounds on the preparation time $T$ across both the slew-limited and amplitude-limited regimes. As discussed in Sec.~\ref{ResDisc}, these bounds analytically corroborate key qualitative features of the exact Pontryagin optimal-control solutions.

\subsection{Geometry of state space and 
Fubini-Study quantum speed limit} \label{GeomFubiniStudy}
The Fubini-Study quantum speed limit (QSL), formulated by Anandan and Aharonov~\cite{Anandan+Aharonov:1990}, gives the shortest possible time a quantum system needs to evolve from one state to another, derived using the Riemannian geometry of the corresponding projective state space and the system's energy uncertainty. This QSL constitutes a generalization of the classic orthogonal-state bound of Mandelstam and Tamm~\cite{Mandelstam+Tamm:1945}
(see also   Refs.~\cite{Deffner+Campbell:17} and \cite{Bengtsson+Zyczkowski:17}). 

Assume that pure states of a quantum system with the 
time-dependent Hamiltonian $H(t)$ reside in the projective Hilbert space $\mathbf{P}(\mathbb{H})$, which is equipped with the Fubini--Study metric. Given an initial pure state $\ket{\psi(t=0)}\equiv \ket{\psi(0)}$ and a final pure state $\ket{\psi(t=T)}\equiv \ket{\psi(T)}$ of the system, their geodesic (Fubiny-Study) distance is given by the angle between them in $\mathbf{P}(\mathbb{H})$:
\begin{equation}
D_{\mathrm{FS}}(\psi(0), \psi(T)) = \arccos
\abs{\braket{\psi(0)}{\psi(T)}} .
\end{equation}
As proven by Anandan and Aharonov~\cite{Anandan+Aharonov:1990}, the instantaneous speed $v(t)$ of the state moving through a projective state space is proportional to its energy uncertainty---i.e., 
$v(t)=\Delta E(t)$ (recall that here $\hbar=1$), where \begin{equation}
\Delta E(t) = \sqrt{\ev{H^2(t)}{\psi(t)} - \ev{H(t)}{\psi(t)}^2} .
\end{equation}
Because the traversed path length $L = \int_0^T v(t)\,dt$ cannot be shorter than the geodesic distance $D_{\mathrm{FS}}$, the evolution time $T$ obeys the  Fubini-Study bound
\begin{equation}
T \ge T_{\mathrm{QSL}} = \overline{\Delta E}^{-1} \arccos\abs{\braket{\psi(0)}{\psi(T)}} ,
\end{equation}
where 
$\overline{\Delta E} \equiv T^{-1}\int_0^T \Delta E(t)\,dt$ stands for the 
time-averaged energy uncertainty;
the lower bound ($T = T_{\mathrm{QSL}}$), the absolute QSL for the system considered, 
is reached if and only if the time-evolved state $\ket{\psi(t)}$ of the system ($0\leq t\leq T$) follows a Fubini--Study geodesic in 
$\mathbf{P}(\mathbb{H})$. When the initial- and final states are orthogonal (i.e., when 
$\braket{\psi(0)}{\psi(T)}=0$), the geodesic distance reaches its maximal value of $\pi/2$ and one readily recovers the Mandelstam--Tamm bound $T_{\mathrm{QSL}}=\pi/(2\overline
{\Delta E})$~\cite{Mandelstam+Tamm:1945}.

Having reviewed the general concepts pertaining to the 
Fubini–Study QSL, one can now apply this framework to the single-excitation subspace of qubit arrays of the type discussed in Sec.~\ref{SystemHamiltCtrl}. Because nearest-neighbor $XX$ coupling and local $Z$ control 
conserve the total excitation number, a nearest-neighbor $XX$-coupled array of $N$ qubits exhibits dynamics confined within the $N$-dimensional subspace spanned by the single-excitation basis states $\{\ket{10\ldots 0}, \ket{01\ldots 0},\dots, \ket{00\ldots 1}\}$. Its corresponding projective state space is $\mathbb{C}P^{N-1}$, a compact K\"ahler manifold of real dimension $2N-2$ (complex dimension $N-1$)~\cite{Bengtsson+Zyczkowski:17}. In the three-qubit case ($N=3$), which is of special interest for the problem at hand, the relevant projective state space is $\mathbb{C}P^{2}$, a $4$-real-dimensional curved K\"ahler manifold. 

The shortest $\mathbb{C}P^{2}$ path from the assumed initial state $\ket{100}$ to the target state $\ket{W_{\pm}}$ requires an effective Hamiltonian coupling qubit $1$ with all other qubits simultaneously. Because in the envisioned three-qubit system there is only nearest-neighbor $XX$ coupling and a local $Z$ control, the system is not moving from $\ket{\psi(0)}=\ket{100}$ to $\ket{\psi(T)}=\ket{W_{+}}$ along the global geodesic. To quantify how closely the system's actual evolution follows the geodesic under a given time-dependent control pulse $B(t)$, one makes use of the geodesic efficiency~\cite{Anandan+Aharonov:1990}, a dimensionless figure of merit that in this case is given by 
\begin{equation}\label{GeodEffic}
\eta_{\mathrm{\scriptscriptstyle GE}} = \frac{D_{\mathrm{FS}}(\ket{100}, \ket{W_{\pm}}) } {\displaystyle\overline{\Delta E}} =\frac{T_{\mathrm{QSL}}}{T_{\mathrm{min}}} .
\end{equation}
Here $D_{\mathrm{FS}}(\ket{100}, |W_{\pm}\rangle)=
\arccos(1/\sqrt{3})$ and 
$\overline{\Delta E}$ must be 
evaluated from the numerical solution of the TDSE 
for the Hamiltonian in Eq.~\eqref{ThreeQubitXX}, whose matrix form is given by Eq.~\eqref{MatrixFormHam}.

Notably, because 
$\ket{W_{+}}$, $\ket{W_{-}}$, and $\ket{W_{3}}$ are LU equivalent (Sec.~\ref{ChiralW}) and have identical overlaps with the initial state $\ket{100}$, they share 
the exact same 
Fubini-Study QSL. In contrast, under the constrained dynamics with local $Z$ control restricted to the first qubit, the broken reflection symmetry of the chain distinguishes the two chiralities and can lead to different minimum preparation times.

\section{The Pontryagin Maximum Principle}\label{PMPsolutions}
The application of the PMP to the generation of chiral $W$ states is presented in this section. First, the general PMP framework and its
use in the realm of quantum state engineering are outlined (Sec.~\ref{sec:pmp_general}). The special case of amplitude-bounded control, including the specific 
state-engineering problem under consideration, is then addressed (Sec.~\ref{sec:pmp_amplitude}), followed by the more complex scenario involving both amplitude and slew-rate bounds (Sec.~\ref{sec:pmp_slew}). Finally, the basic details of the numerical solution of the resulting PMP equations are discussed, along with the rationale for choosing the expectation value of the scalar chirality operator as the figure of merit in the problem under consideration (Sec.~\ref{sec:pmp_numerics}).

\subsection{General formulation and quantum embedding}
\label{sec:pmp_general}
Consider a quantum system whose state is described by a vector $q(t)\in\mathbb{R}^n$, which may represent the real and imaginary parts of a state vector,
or independent components of a density matrix. The system dynamics in the presence of a control field $B(t)$
are described by 
\begin{equation}
\dot{q}(t)=f(q(t),B(t),t).
\label{eq:state_dynamics}
\end{equation}
The control objective is to steer
the system from a prescribed initial state $q(0)=q_0$ toward
a desired target state while minimizing a cost functional of
the form
\begin{equation}
J[B]=\Phi(q(T))
+\int_0^T L(q(t),B(t),t)\,dt.
\label{eq:cost_functional}
\end{equation}
Here, $\Phi$ is a terminal cost quantifying the deviation from
the target state, and $L$ is a running cost accounting for
control effort or auxiliary constraints. The final time $T$ is
treated as fixed unless stated otherwise.

The state of a closed quantum system governed by the Hamiltonian $H(B(t))$ 
can be described either by 
a normalized
state vector $\ket{\psi(t)}$ 
satisfying the TDSE
\begin{equation}
i\frac{d}{dt}\lvert\psi(t)\rangle
=H(B(t))\lvert\psi(t)\rangle,
\label{eq:schrodinger}
\end{equation}
or, more generally, by a density operator $\rho(t)$ evolving according to the Liouville–von Neumann equation
\begin{equation}
\dot{\rho}(t)
=-i[H(B(t)),\rho(t)].
\label{eq:liouville}
\end{equation}
In both cases, the PMP
applies after expressing the dynamics in real coordinates or with a real inner product [for density matrices,
$\operatorname{Tr}(P\dot{\rho})$ with Hermiticity and trace constraints enforced]. For pure-state preparation with a target state
$\lvert\psi_{\mathrm{tgt}}\rangle$, a standard terminal cost is
\begin{equation}
\Phi(\psi(t=T))
=1-\left|
\langle\psi_{\mathrm{tgt}}|\psi(t=T)\rangle
\right|^2,
\label{eq:infidelity}
\end{equation}
whereas for density-matrix dynamics targeting a pure state
$\rho_{\mathrm{tgt}}$ one analogously writes
\begin{equation}
\Phi(\rho(T))
=1-\Tr\!\left[
\rho_{\mathrm{tgt}}\rho(T)
\right].
\label{eq:density_infidelity}
\end{equation}

The Pontryagin Hamiltonian associated with
Eq.~\eqref{eq:cost_functional}, involving the costate $p(t)\in\mathbb{R}^n$, is given by
\begin{equation}
\mathcal{H}(q,p,B,t)
=p^{\mathsf T}f(q,B,t)+L(q,B,t).
\label{eq:pmp_hamiltonian}
\end{equation}
Under standard regularity
assumptions, an optimal trajectory $(q_{\mathrm{opt}},B_{\mathrm{opt}},p_{\mathrm{opt}})$
satisfies the canonical equations
\begin{equation}
\dot{q}_{\mathrm{opt}}(t)
=\frac{\partial\mathcal{H}}{\partial p},
\qquad
\dot{p}_{\mathrm{opt}}(t)
=-\frac{\partial\mathcal{H}}{\partial q},
\label{eq:canonical_equations}
\end{equation}
the pointwise minimization condition
\begin{equation}
B_{\mathrm{opt}}(t)\in
\argmin_{B\in\mathcal{U}}
\mathcal{H}(q_{\mathrm{opt}}(t),p_{\mathrm{opt}}(t),B,t),
\label{eq:pmp_minimization}
\end{equation}
and, for a free terminal state with differentiable $\Phi$, the
transversality condition
\begin{equation}
p_{\mathrm{opt}}(T)=\nabla_q\Phi(q_{\mathrm{opt}}(T)).
\label{eq:transversality}
\end{equation}
For fixed-endpoint steering, endpoint conditions instead follow
from the terminal constraints and their multipliers. Note that
PMP provides necessary conditions and does not by itself
guarantee global optimality.

\subsection{Amplitude-bounded control ($S_{\max}/J^2 \to \infty$)}
\label{sec:pmp_amplitude}
Consider first an amplitude-bounded control field
\begin{equation}
-B_{\max}\leq B(t)\leq B_{\max},
\qquad \mathcal{U}=[-B_{\max},B_{\max}].
\label{eq:amplitude_bound}
\end{equation}
For control-affine dynamics, in which
\begin{equation}
f(q,B,t)=f_0(q,t)+Bf_1(q,t),
\label{eq:control_affine}
\end{equation}
and a $B$-independent running cost, the Hamiltonian is
\begin{equation}
\mathcal{H}=p^{\mathsf T}f_0+B\,p^{\mathsf T}f_1+L.
\label{eq:affine_hamiltonian}
\end{equation}
With the switching function $\varphi(t)=p^{\mathsf T}(t)f_1(q(t),t)$,
pointwise minimization gives
\begin{equation}
B_{\mathrm{opt}}(t)=
\begin{cases}
-B_{\max}, & \varphi(t)>0,\\[2pt]
\:\:\:B_{\max}, & \varphi(t)<0.
\end{cases}
\label{eq:bang_bang}
\end{equation}
If $\varphi(t)=0$ on a nontrivial interval, first-order
minimization is degenerate and singular arcs must be analyzed.
When $\mathcal{H}$ is nonlinear in $B$ or includes a control-dependent running 
cost, one returns directly to
Eq.~\eqref{eq:pmp_minimization}.

In the $\mathbb{C}P^2$ subspace representation for steering $\ket{100}\to\ket{W_+}$~\cite{Pontryagin+:62}, using the projected single-excitation Hamiltonian $H_{\mathrm{sub}}(t) = H_0 + B(t)V_1$ of Eq.~\eqref{MatrixFormHam}, the above general structure specializes to the minimum-time pseudo-Hamiltonian
\begin{equation}
\mathcal{H}_P(\psi,\zeta,B)
=-1+\Im\!\left\langle\zeta(t)\middle|H_0+B(t)V_1\middle|\psi(t)\right\rangle.
\label{eq:cp2_pseudo_hamiltonian}
\end{equation}
Here $\ket{\zeta(t)}\in\mathbb{C}^3$ is the costate whose time evolution is governed by $H_{\mathrm{sub}}(t)$ in Eq.~\eqref{MatrixFormHam} and the transversality condition $\ket{\zeta(T)}=\nu\,\mathcal{X}\ket{\psi(T)}$ ($\nu>0$), where $\mathcal{X}$ is the $3\times 3$ matrix representation of the chirality operator $\chi$ [Eq.~\eqref{matrixP}]. Defining the subspace switching function
\begin{equation}
\varphi_{\mathrm{sub}}(t)
=\Im\!\left\langle\zeta(t)\middle|V_1\middle|\psi(t)\right\rangle,
\label{eq:cp2_switching_function}
\end{equation}
the maximization of 
$\mathcal{H}_P$ over $|B(t)|\leq B_{\max}$ yields a
bang--singular--bang control law~\cite{Boscain+Mason:06}:
\begin{equation}
B_{\mathrm{opt}}(t)=
\begin{cases}
\:\:\:B_{\max}, & \varphi_{\mathrm{sub}}(t)>0,\\
-B_{\max}, & \varphi_{\mathrm{sub}}(t)<0,\\
B_{\mathrm{sing}}(t), & \varphi_{\mathrm{sub}}(t)\equiv 0 \text{ on } [t_1,t_2].
\end{cases}
\label{eq:cp2_bang_singular_bang}
\end{equation}
Higher-order geometric and Lie-bracket proofs of singular
optimality are omitted here for brevity~\cite{Boscain+Mason:06,Boscain+:21}.

\subsection{Joint amplitude and slew-rate bounds}
\label{sec:pmp_slew}
To restrict the rate of change of the control field alongside
its magnitude, one augments the state with $b(t)=B(t)$ and introduces
the slew control $v(t)$:
\begin{equation}
\dot{q}=f(q,b,t),
\qquad \dot{b}=v,
\qquad |v(t)|\leq S_{\max},
\label{eq:augmented_dynamics}
\end{equation}
subject to $|b(t)|\leq B_{\max}$. Denoting the costates for
$q$ and $b$ by $p(t)$ and $u(t)$, the augmented Hamiltonian is
\begin{equation}
\mathcal{H}_{\mathrm{aug}}
=p^{\mathsf T}f(q,b,t)+uv+L(q,b,v,t),
\label{eq:augmented_hamiltonian}
\end{equation}
with canonical equations
\begin{align}
\dot{q} &= \frac{\partial\mathcal{H}_{\mathrm{aug}}}{\partial p},
& \dot{p} &= -\frac{\partial\mathcal{H}_{\mathrm{aug}}}{\partial q},
\label{eq:aug_qp}\\
\dot{b} &= \frac{\partial\mathcal{H}_{\mathrm{aug}}}{\partial u}=v,
& \dot{u} &= -\frac{\partial\mathcal{H}_{\mathrm{aug}}}{\partial b}.
\label{eq:aug_bq}
\end{align}
Minimizing $\mathcal{H}_{\mathrm{aug}}$ over $|v|\leq S_{\max}$ yields
\begin{equation}
v_{\mathrm{opt}}(t)\in
\argmin_{|v|\leq S_{\max}}
\mathcal{H}_{\mathrm{aug}}
(q_{\mathrm{opt}},b_{\mathrm{opt}},p_{\mathrm{opt}},u_{\mathrm{opt}},v,t).
\label{eq:slew_minimization}
\end{equation}
When $L$ is independent of $v$, $v_{\mathrm{opt}}(t)$ is
bang--bang in $u(t)$ ($\pm S_{\max}$), producing linear ramps
in $b(t)$ on nonsingular arcs and requiring singular-arc checks
when $u(t)=0$. It is worth mentioning that a quadratic
penalty $L_{\mathrm{slew}}(v)=\lambda v^2/2$ ($\lambda>0$)
replaces hard switching with $\clip(-u/\lambda,-S_{\max},S_{\max})$,
where $\clip(z,a,b)=\min\{b,\max\{a,z\}\}$, favoring smoother field trajectories.
On the other hand, the hard bounds $(B_{\max},S_{\max})$ utilized here enforce a strict limit on the rate of change.

When both bounds (amplitude and slew rate) are imposed, Eq.~\eqref{eq:slew_minimization}
must be supplemented by state-constraint boundary conditions at
$b=\pm B_{\max}$ so that admissible slopes remain feasible.
In the $\mathbb{C}P^2$ subspace formulation~\cite{Bryson+Ho:75},
promoting $B(t)$ to an augmented state with $\dot{B}(t)=v(t)\in[-S_{\max},S_{\max}]$
and scalar costate $\kappa(t)\in\mathbb{R}$ gives the augmented pseudo-Hamiltonian
\begin{align}
\tilde{\mathcal{H}}_P(\psi,B,\zeta,\kappa,v)
&= -1 + \kappa(t)v(t) \nonumber\\
&\quad + \Im\!\left\langle\zeta(t)\middle|H_0+B(t)V_1\middle|\psi(t)\right\rangle,
\label{eq:cp2_aug_pseudo_hamiltonian}
\end{align}
with costate evolution
$\dot{\kappa}(t)=-\partial\tilde{\mathcal{H}}_P/\partial B=-\varphi_{\mathrm{sub}}(t)$.
Maximizing $\tilde{\mathcal{H}}_P$ with respect to $v(t)$ under
the state constraint $|B(t)|\leq B_{\max}$ yields
\begin{equation}
\dot{B}_{\mathrm{opt}}(t)=
\begin{cases}
\:\:\:S_{\max}, & \kappa(t)>0,\; B(t)<B_{\max},\\
-S_{\max}, & \kappa(t)<0,\; B(t)>-B_{\max},\\
\qquad 0, & B(t)=\pm B_{\max}\text{ (saturation)},\\
\dot{B}_{\mathrm{sing}}(t), & \kappa(t)\equiv 0\text{ (singular arc)}.
\end{cases}
\label{eq:cp2_slew_control_law}
\end{equation}
Together with the dimensionless scaling $(B_{\max}/J, S_{\max}/J^2, JT_{\min})$,
this law accounts for the four dynamical regimes (singular,
bang--bang, trapezoidal, and triangular) shown in
Figs.~\ref{fig:phase_diagram}--\ref{fig:geodesic_efficiency}.

\subsection{Numerical considerations: expected chirality vs. target-state fidelity}
\label{sec:pmp_numerics}

The PMP boundary-value and minimum-time problems are solved numerically using Python routines, combining ordinary differential equation (ODE) integration for the coupled state--costate dynamics with shooting/collocation and constrained nonlinear optimization---via \texttt{scipy.integrate}~\cite{integrate_scipy} and \texttt{scipy.optimize}~\cite{optimize_scipy}---to enforce endpoint and control bounds across the $(S_{\max}/J^2, B_{\max}/J)$ parameter grid.

From a numerical standpoint, replacing the target-state fidelity $F_{+}(T)$ [cf.\ Eq.~\eqref{StateFidelity}] with the terminal expectation value of the scalar chirality operator, $\langle\chi\rangle_{t=T} = \bra{\psi(T)}\mathcal{X}\ket{\psi(T)}$ (recall Sec.~\ref{ChiralFigMerit}), offers three distinct advantages:

\textit{(i) Built-in chiral discrimination.}---The target fidelity $F_{+}(t)$ assigns $0$ to both $\ket{W_3}$ and $\ket{W_-}$ because both states are orthogonal to $\ket{W_+}$. By contrast, within the single-excitation subspace $\langle\chi\rangle_t = F_+(t) - F_-(t)$ assigns $+1$ to $\ket{W_+}$, $0$ to $\ket{W_3}$, and $-1$ to $\ket{W_-}$, thus acting as a signed chiral order parameter along the entire trajectory.

\textit{(ii) Nonvanishing optimization gradients.}---Near states orthogonal to $\ket{W_+}$, the fidelity gradient $\nabla F_+$ suffers from vanishing-gradient plateaus, whereas $\nabla\langle\chi\rangle$ simultaneously attracts the trajectory toward $\ket{W_+}$ and actively repels it from the opposite-chirality state $\ket{W_-}$.

\textit{(iii) Linear Pontryagin transversality.}---Maximizing $\langle\chi\rangle_T$ replaces the phase-sensitive state-overlap condition with a linear Hermitian transversality condition on the terminal costate [$\ket{\zeta(T)} = \nu\,\mathcal{X}\ket{\psi(T)}$ with $\nu > 0$ in the $\mathbb{C}^3$ subspace representation, corresponding to Eq.~\eqref{eq:transversality} in real coordinates].

\section{Generation of chiral $W$ states: Results and discussion}\label{ResDisc}
In the following, the results are presented and discussed for the PMP-based generation of the chiral $W$ state $\ket{W_+}$. The amplitude-constrained scenario is first discussed (Sec.~\ref{AmplConstraint}), followed by an analysis of the more practically realistic scenario that, in addition to a bound on the control-field amplitude, also involves a bound on the slew rate of this field (Sec.~\ref{AmplSlewConstraint}). Based on an exact discrete symmetry of the open chain, the generation of $\ket{W_+}$ is then linked to that of its opposite-chirality counterpart $\ket{W_-}$ and compared quantitatively with the permutationally symmetric state $\ket{W_3}$ (Sec.~\ref{subsec:chiral_w_comparison}). Finally, the case of vanishing endpoint controls [$B(0) = B(T) = 0$] is examined, with emphasis on the physical circumstances under which this constraint is warranted and its impact on the minimum state-preparation times (Sec.~\ref{sec:VanishEndpCtrl}).

\subsection{Amplitude-constrained scenario} \label{AmplConstraint}
Before analyzing the joint $(S_{\max}/J^2, B_{\max}/J)$ parameter space, it is instructive to establish the conventional Pontryagin baseline in which only the peak field amplitude $|B(t)| \le B_{\max}$ is bounded ($S_{\max}/J^2 \to \infty$). In this slew-unconstrained limit, optimal protocols can execute instantaneous transitions between the amplitude bounds $\pm B_{\max}/J$ and intermediate singular arcs, achieving the shortest amplitude-limited steering time $JT_{\min}$ for a given $B_{\max}/J$ along with a correspondingly high geodesic efficiency $\eta_{\mathrm{\scriptscriptstyle GE}}$. Imposing a finite upper bound $S_{\max}$ on $|\dot{B}(t)|$ precludes these discontinuous jumps, causing the optimal control structure and minimum steering time to depart from this baseline across the four regimes mapped below.

\begin{figure}[t]
\centering
\includegraphics[width=0.925\columnwidth]{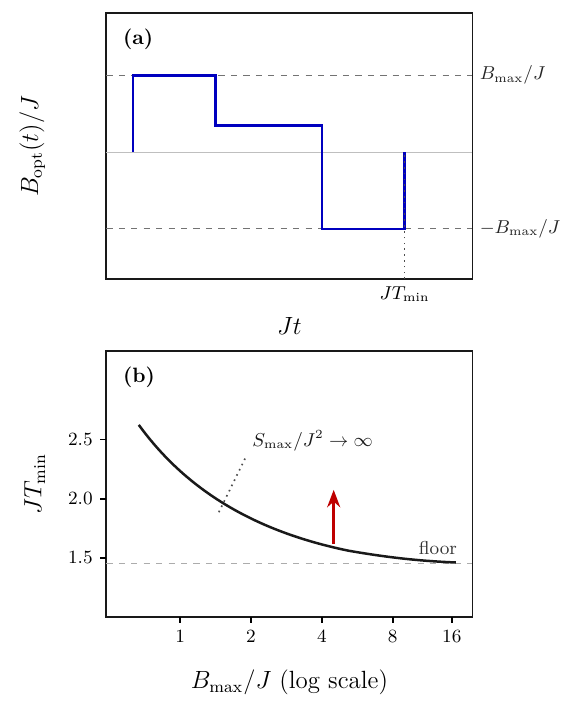}
\caption{Amplitude-constrained baseline ($S_{\max}/J^2 \to \infty$) for steering $\ket{100}\to\ket{W_+}$ on $\mathbb{C}P^2$ via the optimal control field $B_{\mathrm{opt}}(t)/J$ under the scalar chirality objective $\chi$. (a)~Representative bang--singular--bang control profile bounded by $\pm B_{\max}/J$ over the minimum dimensionless steering time $JT_{\min}$. (b)~Dependence of the amplitude-only minimum steering time $JT_{\min}$ on $B_{\max}/J$ (solid curve), approaching the fundamental quantum speed limit (horizontal dashed line labeled ``floor'') as $B_{\max}/J \to \infty$. The red upward arrow indicates the increase in $JT_{\min}$ induced by imposing a finite slew-rate bound $S_{\max}$.}
\label{fig:conventional_baseline}
\end{figure}

Figure~\ref{fig:conventional_baseline} separates the pulse structure of the slew-unconstrained Pontryagin baseline from the resulting scaling of $JT_{\min}$. Panel~(a) illustrates the defining feature of the $S_{\max}/J^2 \to \infty$ limit: instantaneous jumps between the boundary values $\pm B_{\max}/J$ and an intermediate singular interval, where the switching function $\varphi_{\mathrm{sub}}(t)$ of Eq.~\eqref{eq:cp2_switching_function} governs all transitions without any derivative costate $\kappa(t)$ (cf.\ Sec.~\ref{sec:pmp_amplitude}). Panel~(b) shows the monotonic decrease of $JT_{\min}$ as $B_{\max}/J$ increases, asymptotically approaching the sub-Riemannian speed limit ($JT_{\min} \approx 1.45$) set by the native nearest-neighbor $XX$ interaction. Crucially, for any finite slew-rate bound $S_{\max}$, the $S_{\max}/J^2 \to \infty$ curve serves strictly as an unattainable lower bound: finite-slope ramps elevate $JT_{\min}$ above this baseline (red arrow) to an extent governed by the interplay between $B_{\max}$ and $S_{\max}$.

\subsection{Joint amplitude- and slew-rate-constrained scenario: Phase diagram and dynamical regimes}
\label{AmplSlewConstraint}
Mapping the dimensionless minimum steering time $JT_{\min}$ across the logarithmic $(S_{\max}/J^2, B_{\max}/J)$ plane reveals how the amplitude and slew-rate bounds compete in steering $\ket{100}\to\ket{W_\pm}$ on $\mathbb{C}P^2$ under the chirality objective $\mathcal{X}$. At large $S_{\max}/J^2$ and high $B_{\max}/J$, the system occupies Regime~I (singular-dominated), where the optimal pulse incorporates singular arcs and $JT_{\min}$ approaches its unconstrained minimum ($JT_{\min} \lesssim 1.80$) as both bounds are relaxed. Lowering $B_{\max}/J$ at large $S_{\max}/J^2$ induces a transition across a nearly horizontal phase boundary ($B_{\max}/J \approx 2.8$) into Regime~II (bang--bang), where saturation at the amplitude bounds $\pm B_{\max}$ governs the transfer time. Conversely, restricting $S_{\max}/J^2$ drives the system into Regime~IV (slew-limited triangular), where slew-rate bottlenecks prevent the pulse from reaching $B_{\max}$ and dominate $T_{\min}$ even at large available field amplitudes. Regime~III (mixed trapezoidal) occupies the lower-left crossover region where both $B_{\max}$ and $S_{\max}$ actively constrain the pulse profile, producing finite-slope ramps connecting constant-amplitude plateaus at $\pm B_{\max}$.

\begin{figure}[t!]
\centering
\includegraphics[width=0.975\columnwidth]{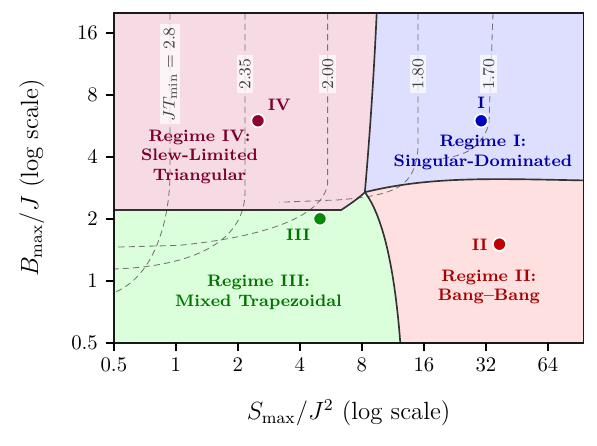}
\caption{Optimal-control phase diagram on a logarithmic $(S_{\max}/J^2, B_{\max}/J)$ plane for steering $\ket{100}\to\ket{W_+}$ on $\mathbb{C}P^2$ via the optimal control field $B_{\mathrm{opt}}(t)/J$ and scalar chirality objective $\chi$. Dashed contours mark constant dimensionless minimum steering time $JT_{\min}$, while solid black lines separate the parameter space into four optimal-control regimes: Regime~I (singular-dominated), Regime~II (amplitude-limited bang--bang), Regime~III (mixed trapezoidal), and Regime~IV (slew-limited triangular). Markers \textbf{I}--\textbf{IV} indicate the four representative operating points used for the pulse-shape comparison (Fig.~\ref{fig:pulse_regimes}).}
\label{fig:phase_diagram}
\end{figure}

Inspecting Fig.~\ref{fig:phase_diagram} along orthogonal cuts clarifies the distinct roles of the two constraints. Along a vertical cut at large fixed $S_{\max}/J^2$ (e.g., $S_{\max}/J^2 \approx 30$), decreasing $B_{\max}/J$ moves the system from Regime~I into Regime~II: once amplitude saturation sets in, further tightening $B_{\max}/J$ forces progressively longer dwell times at $\pm B_{\max}$, causing the dashed $JT_{\min}$ contours ($1.70$ and $1.80$) to bend sharply toward the horizontal just below the Regime~I--II boundary. By contrast, along a vertical cut at small fixed $S_{\max}/J^2$ (e.g., $S_{\max}/J^2 \approx 2$), increasing $B_{\max}/J$ moves the system from the trapezoidal crossover (Regime~III) into Regime~IV, where the iso-time contours ($2.00$, $2.35$, and $2.8$) become vertical. This insensitivity of $JT_{\min}$ to $B_{\max}/J$ in Regime~IV reflects the saturation of the triangular pulse geometry: once $B_{\max}$ exceeds the peak amplitude reachable within the slew-rate limit, further increasing the amplitude bound yields no reduction in $T_{\min}$ unless $S_{\max}/J^2$ is simultaneously increased. Finally, markers \textbf{I}--\textbf{IV} indicate representative operating points across these four distinct control structures.

\begin{figure}[t!]
\centering
\includegraphics[width=0.975\columnwidth]{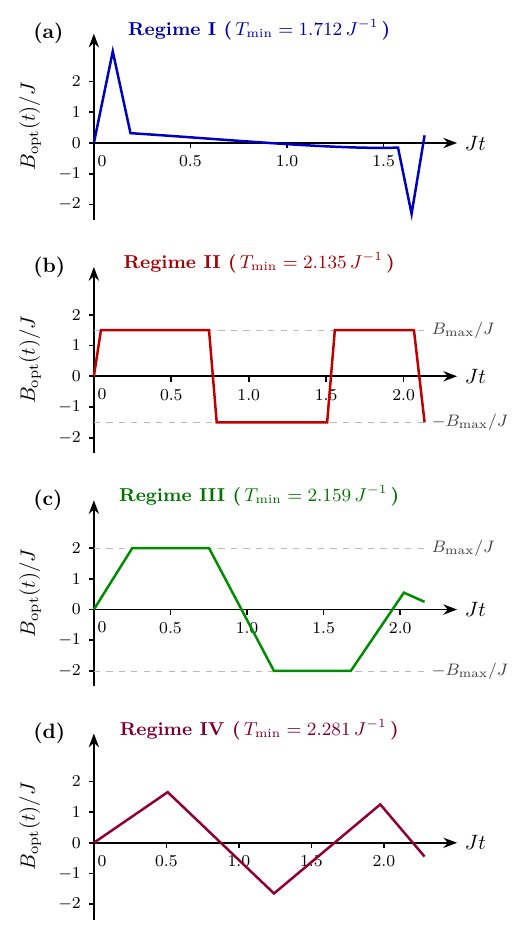}
\caption{Representative optimal control pulses $B_{\mathrm{opt}}(t)/J$ driving $\ket{100}\to\ket{W_\pm}$ on $\mathbb{C}P^2$ across the four control regimes (markers \textbf{I}--\textbf{IV} in Fig.~\ref{fig:phase_diagram}): (a)~Regime~I ($T_{\min} = 1.712\,J^{-1}$, $B_{\max}/J = 6.0$, $S_{\max}/J^2 = 30$), featuring rapid boundary spikes into a slowly varying singular arc; (b)~Regime~II ($T_{\min} = 2.135\,J^{-1}$, $B_{\max}/J = 1.5$, $S_{\max}/J^2 = 40$), dominated by amplitude-saturated bang--bang switching between $\pm B_{\max}/J$; (c)~Regime~III ($T_{\min} = 2.159\,J^{-1}$, $B_{\max}/J = 2.0$, $S_{\max}/J^2 = 5.0$), exhibiting constant-amplitude plateaus connected by finite-slope ramps; and (d)~Regime~IV ($T_{\min} = 2.281\,J^{-1}$, $B_{\max}/J = 6.0$, $S_{\max}/J^2 = 2.5$), where the slew-rate bound constrains the pulse to piecewise-linear triangular segments well below $\pm B_{\max}/J$.}
\label{fig:pulse_regimes}
\end{figure}

Comparing the optimal control waveforms $B_{\mathrm{opt}}(t)/J$ at the four representative operating points \textbf{I}--\textbf{IV} reveals how the active constraints reshape the pulse structure and govern the minimum steering time $T_{\min}$ (Fig.~\ref{fig:pulse_regimes}). Furthermore, the four profiles illustrate the distinct activation of state and control bounds within the augmented Pontryagin optimality conditions~\eqref{eq:cp2_slew_control_law} (Sec.~\ref{sec:pmp_slew}).

In Fig.~\ref{fig:pulse_regimes}(a) (Regime~I), the large slew-rate bound ($S_{\max}/J^2 = 30$) enables rapid initial and terminal excursions that quickly transition into and out of a slowly varying singular-like interior arc without ever reaching the $B_{\max}/J = 6.0$ bound, yielding a compact transfer time ($T_{\min} = 1.712\,J^{-1}$); here, the entry and exit junctions of the singular arc represent the primary source of numerical sensitivity during shooting and collocation (Sec.~\ref{sec:pmp_numerics}). In Fig.~\ref{fig:pulse_regimes}(b) (Regime~II), the restrictive amplitude bound ($B_{\max}/J = 1.5$) dominates despite the large slew rate ($S_{\max}/J^2 = 40$), producing a quasi-bang--bang profile in which the control alternates between saturated plateaus at $\pm B_{\max}/J$ and rapid polarity reversals governed by sign changes of the derivative costate $\kappa(t)$. In Fig.~\ref{fig:pulse_regimes}(c) (Regime~III), the intermediate ratio $S_{\max}/(JB_{\max}) = 2.5$ yields a trapezoidal waveform in which finite-duration ramps at $|\dot{B}| = S_{\max}$ bridge the saturated plateaus at $\pm B_{\max}/J$, naturally suppressing high-frequency spectral components relative to Regimes~I and~II. Finally, in Fig.~\ref{fig:pulse_regimes}(d) (Regime~IV), although the amplitude bound ($B_{\max}/J = 6.0$) is identical to that of panel~(a), the tight slew-rate limit ($S_{\max}/J^2 = 2.5$) prevents the field from reaching saturation: the derivative $\dot{B}(t)$ switches directly between $\pm S_{\max}$ along piecewise-linear triangular segments peaking below $2\,J$, lengthening $T_{\min}$ to $2.281\,J^{-1}$.

\begin{figure}[t]
\centering
\includegraphics[width=0.925\columnwidth]{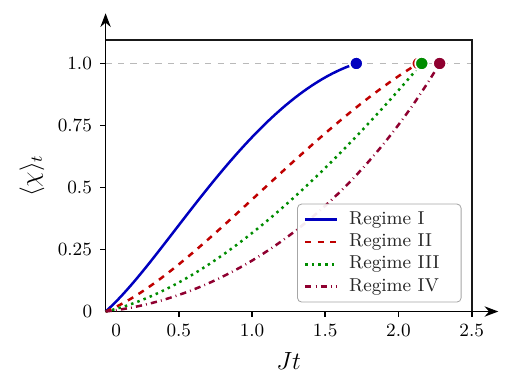}
\caption{Time dependence of the scalar chirality expectation value $\langle\chi\rangle_t$ from $Jt = 0$ to the minimum steering time $JT_{\min}$ for steering $\ket{100}\to\ket{W_+}$ on $\mathbb{C}P^2$ under the optimal control field $B_{\mathrm{opt}}(t)/J$, shown for representative parameter pairs $(B_{\max}/J, S_{\max}/J^2)$ across Regimes~I--IV: $(6.0, 30)$, $(1.5, 40)$, $(2.0, 5.0)$, and $(6.0, 2.5)$. Filled markers denote the terminal times $JT_{\min}$ at which $\langle\chi\rangle_{T_{\min}} = 1$ is reached, and the horizontal dashed line marks the target value $\langle\chi\rangle = 1$.}
\label{fig:chirality_evolution}
\end{figure}

\begin{figure}[t!]
\centering
\includegraphics[width=0.975\columnwidth]{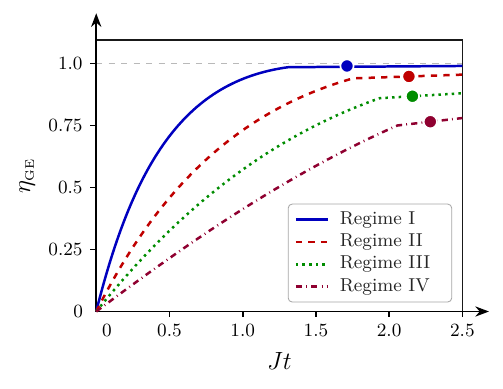}
\caption{Geodesic efficiency $\eta_{\mathrm{\scriptscriptstyle GE}}$ as a function of dimensionless evolution time $Jt$ across the four control regimes for steering $\ket{100}\to\ket{W_+}$ on $\mathbb{C}P^2$ under the optimal control field $B_{\mathrm{opt}}(t)/J$ and scalar chirality objective $\chi$. Filled markers on each curve indicate the minimum steering time $T_{\min}$ (in units of $J^{-1}$) for the corresponding regime parameters $(B_{\max}/J, S_{\max}/J^2)$, and the horizontal dashed line marks the geodesic bound $\eta_{\mathrm{\scriptscriptstyle GE}} = 1$.}
\label{fig:geodesic_efficiency}
\end{figure}

Turning next to the dynamical buildup 
of chirality, the time evolution of 
the scalar chirality expectation 
value $\langle\chi\rangle_t$ from $\langle\chi\rangle_0 = 0$ to $\langle\chi\rangle_{T_{\min}} = 1$ illustrates how the four dynamical regimes pace the state transfer $\ket{100}\to\ket{W_+}$ on $\mathbb{C}P^2$ under the optimal control field $B_{\mathrm{opt}}(t)/J$ (Fig.~\ref{fig:chirality_evolution}). Across the four representative operating points, every trajectory reaches the target value $\langle\chi\rangle_{T_{\min}} = 1$ at its respective minimum steering time $JT_{\min}$, while the rate of intermediate chirality buildup follows the same ordering as the phase diagram: Regime~I ($JT_{\min} = 1.712$) accumulates chirality most rapidly via singular-assisted evolution, followed closely by Regime~II ($JT_{\min} = 2.135$) and Regime~III ($JT_{\min} = 2.159$) near the bang--trapezoidal crossover, and finally Regime~IV ($JT_{\min} = 2.281$), where slew-rate limits defer the steepest rise until the latter part of the protocol. Combined with the geodesic efficiency $\eta_{\mathrm{\scriptscriptstyle GE}}(t)$ shown in Fig.~\ref{fig:geodesic_efficiency}, these trajectories demonstrate that finite slew-rate constraints not only extend $T_{\min}$ but also qualitatively alter the intermediate dynamical path on $\mathbb{C}P^2$.

A notable feature in Fig.~\ref{fig:chirality_evolution} is the close proximity of the Regime~II and Regime~III curves compared with the wide separation between Regimes~I and~IV. Because $\chi$ acts as a signed chiral observable with nonvanishing gradients along the transfer path (Sec.~\ref{sec:pmp_numerics}), once the slew rate is sufficient to establish the initial relative-phase locking, replacing sharp bang--bang transitions (Regime~II) with finite-slope trapezoidal ramps (Regime~III) perturbs the intermediate $\langle\chi\rangle_t$ trajectory only slightly and increases the dimensionless transfer time by merely $\Delta(JT_{\min}) = 0.024$. By contrast, the delayed acceleration in Regime~IV reflects an initial ramp-limited lag: while $|B_{\mathrm{opt}}(t)|$ increases slowly under a restrictive $S_{\max}$, population transfer and relative-phase accumulation proceed slowly, requiring a steeper late-stage ascent once the control field reaches substantial amplitude.

Further geometric characterization of the state-preparation protocols is provided by the time-dependent geodesic efficiency $\eta_{\mathrm{\scriptscriptstyle GE}}(t)$ [cf.\ Eq.~\eqref{GeodEffic}], shown in Fig.~\ref{fig:geodesic_efficiency}. The evolution of $\eta_{\mathrm{\scriptscriptstyle GE}}(t)$ reveals a direct correspondence between time optimality and geometric efficiency: regimes that reach the target state fastest also track the $\mathbb{C}P^2$ geodesic most closely. Across the four representative operating points, both the initial growth rate and the terminal value at $T_{\min}$ follow the ordering $\text{I} > \text{II} > \text{III} > \text{IV}$, inverse to that of the dimensionless minimum steering times ($JT_{\min} = 1.712, 2.135, 2.159, 2.281$). Regime~I remains closest to the unit geodesic bound ($\eta_{\mathrm{\scriptscriptstyle GE}} \approx 0.99$ at $T_{\min}$), whereas amplitude saturation in Regime~II incurs only a modest geometric penalty ($\eta_{\mathrm{\scriptscriptstyle GE}} \approx 0.95$ at $T_{\min}$). Introducing finite-slope ramps in Regime~III ($\eta_{\mathrm{\scriptscriptstyle GE}} \approx 0.87$) and, more markedly, strict slew-rate limits in Regime~IV ($\eta_{\mathrm{\scriptscriptstyle GE}} \approx 0.77$) forces larger deviations from the minimal-length path on $\mathbb{C}P^2$, demonstrating that $S_{\max}$ imposes a substantially larger geometric penalty than $B_{\max}$ alone. For $t > T_{\min}$, once the target state has been reached and the control field is switched off, $\eta_{\mathrm{\scriptscriptstyle GE}}(t)$ saturates onto a flat plateau. Note that the filled markers at $T_{\min}$ denote endpoint efficiencies evaluated at each regime's respective optimal duration rather than successive points along a single trajectory.

Comparing Fig.~\ref{fig:geodesic_efficiency} directly with Fig.~\ref{fig:chirality_evolution} highlights why time optimality and geometric efficiency serve as complementary diagnostics. Although the system still attains $\langle\chi\rangle_{T_{\min}} = 1$ under a restrictive slew-rate bound, its traversed path length on $\mathbb{C}P^2$ increases substantially: between Regimes~I and~IV, $JT_{\min}$ rises by $33.2\%$ ($1.712 \to 2.281$), while the terminal geodesic efficiency drops from $\eta_{\mathrm{\scriptscriptstyle GE}} \approx 0.99$ to $\approx 0.77$. From an experimental standpoint, operating in Regime~III offers an advantageous compromise—retaining high geodesic efficiency ($\eta_{\mathrm{\scriptscriptstyle GE}} \approx 0.87$) without requiring the abrupt switching of Regimes~I and~II—whereas strongly slew-limited operation in Regime~IV becomes unfavorable in platforms with short coherence times.

\subsection{Comparison of the 
states $\ket{W_+}$, $\ket{W_-}$, and 
$\ket{W_3}$: Preparation times 
and encoding implications}
\label{subsec:chiral_w_comparison}
Given that the $(S_{\max}/J^2, B_{\max}/J)$ phase diagram in Fig.~\ref{fig:phase_diagram} was computed explicitly---using the PMP---for the $\chi$-directed $\ket{W_+}$ target state with actuator qubit $n_c = 1$, it is pertinent to now examine how these results extend to the opposite-chirality state $\ket{W_-}$ and the conventional (permutationally symmetric) $W$ state $\ket{W_3}$. Although all three states belong to the same local-unitary ($\mathrm{LU}$) equivalence class~\cite{Stojanovic:26}, they are inequivalent under symmetric global operations $U^{\otimes 3}$, and $\mathrm{LU}$ equivalence alone does not automatically guarantee equal minimum preparation times under a single-site control field $B(t)$ subject to $(B_{\max}, S_{\max})$ bounds (cf.\ Sec.~\ref{GeomFubiniStudy}).

For an open three-qubit $XX$ chain ($n = 1, 2, 3$), however, an exact discrete symmetry directly relates the optimal control problems for $\ket{W_+}$ and $\ket{W_-}$. Specifically, let $Z_2$ denote the Pauli-$Z$ operator acting on the central qubit, and let $K$ denote complex conjugation in the computational basis $\{\ket{0}, \ket{1}\}^{\otimes 3}$. Because the open chain is bipartite, $Z_2$ anticommutes with the nearest-neighbor $XX$ interaction $H_{XX} = J\sum_{n=1}^2 (X_n X_{n+1} + Y_n Y_{n+1})$ while commuting with the local $Z$-control term $B(t)Z_{n_c}$ for any control actuator site $n_c \in \{1, 2, 3\}$:
\begin{equation}
Z_2 H_{XX} Z_2 = -H_{XX}, \qquad Z_2 Z_{n_c} Z_2 = Z_{n_c}.
\end{equation}
Since both $H_{XX}$ and $Z_{n_c}$ are real symmetric matrices in the computational basis, the antiunitary operator $\mathcal{T} = Z_2 K$ transforms the total Hamiltonian $H[B(t)] = H_{XX} + B(t)Z_{n_c}$ according to $\mathcal{T} H[B(t)] \mathcal{T}^{-1} = -H[-B(t)]$, leaving the time-dependent Schr\"odinger equation invariant under the simultaneous mapping
\begin{equation}
B(t) \;\longmapsto\; -B(t), \qquad \ket{\psi(t)} \;\longmapsto\; \mathcal{T}\ket{\psi(t)} = Z_2\ket{\psi^*(t)}.
\end{equation}
Applying $\mathcal{T}$ to the initial and target states leaves $\ket{100}$ invariant ($\mathcal{T}\ket{100} = \ket{100}$) and maps $\ket{W_+}$ to
\begin{eqnarray}
\mathcal{T}\ket{W_+} &=& \frac{1}{\sqrt{3}}\left(\ket{100} - e^{-i2\pi/3}\ket{010} + e^{-i4\pi/3}\ket{001}\right) \nonumber\\
&\equiv& Z_2\ket{W_-}.
\end{eqnarray}
Because the symmetric constraints $|B(t)| \le B_{\max}$ and $|\dot{B}(t)| \le S_{\max}$ are invariant under sign inversion $B(t) \mapsto -B(t)$, any optimal pulse $B_{\mathrm{opt}}(t)$ that steers $\ket{100} \to \ket{W_+}$ in minimum time $T_{\min}$ immediately implies that the inverted pulse $-B_{\mathrm{opt}}(t)$ steers $\ket{100} \to Z_2\ket{W_-}$ in the exact same minimum time $T_{\min}$. Since the remaining single-qubit $Z_2$ phase gate can be implemented as a zero-duration virtual-$Z$ frame update in hardware (such as superconducting transmon processors) or absorbed into subsequent operations, the entire $(S_{\max}/J^2, B_{\max}/J)$ phase diagram of Fig.~\ref{fig:phase_diagram} for $n_c = 1$ transfers identically to $\ket{W_-}$ without requiring a separate numerical sweep. Moreover, this property is advantageous for noiseless-subsystem encodings that utilize both chiral sectors jointly~\cite{Stojanovic:26}, as switching between $\ket{W_+}$ and $\ket{W_-}$ requires only a sign inversion of the control pulse combined with a virtual-$Z$ frame shift.

By contrast, preparing the permutationally symmetric state $\ket{W_3}$ is not related to $\ket{W_+}$ by a symmetry of $H[B(t)]$, and direct numerical calculations based on the Pontryagin framework of Sec.~\ref{sec:pmp_numerics} (with $n_c = 1$) show that generating $\ket{W_+}$ is consistently faster than generating $\ket{W_3}$ across all constraint regimes. Comparing the dimensionless minimum preparation times $JT_{\min}$ for $\ket{W_+}$ versus $\ket{W_3}$ yields:
\begin{itemize}
\item large-amplitude benchmark ($B_{\max}/J = 5.0,\\\, S_{\max}/J^2 \to \infty$): $1.551$ vs.\ $1.864$\\
($16.8\%$ faster for $\ket{W_+}$);
\item amplitude-limited regime ($B_{\max}/J = 1.5,\\
\, S_{\max}/J^2 \to \infty$): 
$2.115$ vs.\ $2.590$ ($18.3\%$ faster);
\item mixed trapezoidal regime ($B_{\max}/J = 2.0,\\
\, S_{\max}/J^2 = 5.0$): $2.159$ vs.\ $2.538$ ($14.9\%$ faster);
\item slew-limited regime ($B_{\max}/J = 10.0,\\
\, S_{\max}/J^2 = 1.0$): $2.765$ vs.\ $3.180$ ($13.1\%$ faster).
\end{itemize}
Across all four constraint regimes, steering into the chiral sector $\ket{W_+}$ reduces the minimal preparation time by $13\%$--$18\%$ relative to $\ket{W_3}$, while $\ket{W_3}$ itself remains accessible from $\ket{W_+}$ via single-qubit diagonal phase gates (Sec.~\ref{SymmLUequiv}) whenever platform-native virtual-$Z$ operations are available.

Because the practical efficacy of passive error avoidance relies on preparing logical codewords well within the coherence time of the hardware, both the $13\%$--$18\%$ speedup over $\ket{W_3}$ and the effortless switching between $\ket{W_+}$ and $\ket{W_-}$ directly enhance the feasibility of chiral-$W$ noiseless-subsystem encodings~\cite{Stojanovic:26}. In particular, this capability is most compelling in architectures with closely spaced qubits exposed to spatially correlated collective noise---such as superconducting transmon arrays subject to shared flux or electromagnetic fluctuations, trapped-ion chains driven by global laser beams, and tightly packed neutral-atom tweezer registers---where native $XX$ couplings and hardware-efficient virtual-$Z$ frame updates are readily available. Within these platforms, rapid time-optimal preparation of $\ket{W_\pm}$ can either serve directly as a low-overhead passive memory element for small logical registers or act as a fast, high-fidelity state-preparation primitive concatenated into larger fault-tolerant architectures.

\subsection{Vanishing endpoint controls: $B(0) = B(T) = 0$}
\label{sec:VanishEndpCtrl}
In the preceding sections, the boundary values $B(0)$ and $B(T)$ were left unconstrained for both fundamental and practical reasons. From a theoretical standpoint, free endpoints establish the intrinsic, architecture-independent quantum speed limit for a given $(B_{\max}, S_{\max})$ pair, while Pontryagin's transversality conditions automatically fix the corresponding boundary costates and keep the two-point boundary value problem minimal. Physically, moreover, not all hardware architectures require the control field to return to zero: in trapped-ion or neutral-atom platforms where local detunings are applied via acousto-optic modulators (AOMs) with nanosecond rise times~\cite{Hauck+:21,Hauck+Stojanovic:22,Hauck+Stojanovic:26}, or in setups utilizing fast DC-coupled bias offsets, the actuator qubit can be initialized and parked at a nonzero static detuning without inducing harmful transients---particularly when state preparation is embedded within a larger pulse sequence. In many solid-state implementations, however, such as superconducting transmon processors driven through finite-bandwidth flux-bias lines, imposing the vanishing endpoint condition $B(0) = B(T) = 0$ is essential for hardware compatibility, spectral selectivity, and protocol modularity. In these setups, step-like jumps at the pulse boundaries induce signal ringing, flux transients, and spectral leakage that cause crosstalk or population loss, whereas starting and ending at $B = 0$ keeps the actuator qubit on resonance with the array outside the control window and allows seamless concatenation with subsequent operations.

\begin{figure}[t]
\centering
\includegraphics[width=0.95\columnwidth]{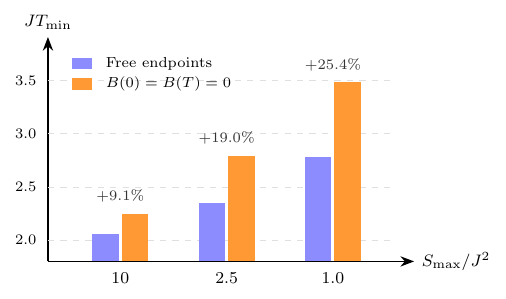}
\caption{Comparison of dimensionless minimum steering times $JT_{\min}$ at fixed $B_{\max} = 2.0\,J$ with free versus vanishing [$B(0)=B(T)=0$] endpoints across three slew-rate bounds ($S_{\max}/J^2 = 10$, $2.5$, and $1.0$), illustrating the growing boundary-ramp penalty as $S_{\max}$ decreases.}
\label{fig:endpoint_penalty}
\end{figure}

Enforcing $B(0) = B(T) = 0$ alongside the amplitude bound $|B(t)| \le B_{\max}$ and slew-rate bound $|\dot{B}(t)| \le S_{\max}$ [cf.\ Eq.~\eqref{eq:cp2_slew_control_law} in Sec.~\ref{sec:pmp_slew}] introduces mandatory boundary ramps that increase $JT_{\min}$. As shown in Fig.~\ref{fig:endpoint_penalty} for $B_{\max} = 2.0\,J$, even at a relatively fast slew rate ($S_{\max}/J^2 = 10$), enforcing vanishing endpoints increases $JT_{\min}$ from $2.058$ to $2.245$ ($+9.1\%$). Once $S_{\max}/J^2$ enters the ramp-dominated regime, the overhead rises to $+19.0\%$ ($2.345 \to 2.790$) at $S_{\max}/J^2 = 2.5$ and $+25.4\%$ ($2.780 \to 3.485$) at $S_{\max}/J^2 = 1.0$. Because the boundary ramps consume a duration $\sim B_{\mathrm{peak}}/S_{\max}$ during which the field amplitude is reduced, less time remains at full amplitude to accumulate the relative phase and entanglement required for state transfer. Consequently, the total time penalty exceeds the bare duration of the turn-on and turn-off ramps alone, growing disproportionately as $S_{\max}$ decreases.

It is worth noting that the main qualitative trends observed across Figs.~\ref{fig:conventional_baseline}, \ref{fig:phase_diagram}, and~\ref{fig:endpoint_penalty} are also captured analytically by the chirality-based quantum-speed-limit bounds derived in Appendix~\ref{QSLchirality}. Specifically, the operator-norm bounds in Eqs.~\eqref{eq:qsl_slew} and~\eqref{eq:qsl_trap} directly exhibit both the complete insensitivity of $T_{\min}$ to $B_{\max}$ in the slew-limited regime (Regime~IV) and the additive $\propto B_{\max}^2/S_{\max}$ ramp overhead induced by vanishing endpoint controls, while their comparison against the exact sub-Riemannian floor ($JT_{\min} \approx 1.45$) highlights the fundamental role of the finite nearest-neighbor $XX$ coupling strength $J$ in generating tripartite entanglement from a local single-site drive.

\section{Summary and Conclusions} \label{SummConcl}
In summary, this paper addressed the generation of three-qubit chiral $W$ states in a linear qubit array with nearest-neighbor $XX$ coupling and a local $Z$ control acting on the first qubit. By harnessing subspace controllability of this system on the single-excitation subspace, the problem of finding the time-dependence of the control field that allows the generation of chiral $W$ states in the shortest possible time was turned into a low-dimensional problem of quantum optimal control. This problem was solved using the Pontryagin maximum principle in two different physical scenarios---the conventional amplitude-constrained scenario and the practically relevant yet rarely discussed scenario with joint amplitude- and slew-rate constraints.

Mapping the dimensionless minimum steering time $JT_{\min}$ (with coupling strength $J$) across the plane of maximum field amplitude $B_{\max}$ and maximum slew rate $S_{\max}$ revealed four distinct optimal-control regimes: a singular-dominated regime at large $B_{\max}$ and $S_{\max}$, an amplitude-limited bang--bang regime, a mixed trapezoidal crossover regime, and a slew-limited triangular regime in which $T_{\min}$ becomes insensitive to further increases in $B_{\max}$. Accompanying analyses of the chirality buildup $\langle\chi\rangle_t$ and the geodesic efficiency $\eta_{\mathrm{\scriptscriptstyle GE}}(t)$ on $\mathbb{C}P^2$ showed that time optimality and geometric efficiency follow the same regime hierarchy, with the mixed trapezoidal regime offering a favorable practical balance between near-geodesic efficiency ($\eta_{\mathrm{\scriptscriptstyle GE}} \approx 0.87$) and smooth, finite-slope pulse profiles. Furthermore, it was shown that on an open $XX$ chain, an exact antiunitary sublattice symmetry maps the optimal pulse $B_{\mathrm{opt}}(t)$ for $\ket{W_+}$ directly onto $-B_{\mathrm{opt}}(t)$ for $\ket{W_-}$ (up to a single-qubit $Z_2$ phase gate), ensuring identical minimum preparation times for both chiral sectors across the entire phase diagram. Direct numerical comparisons also demonstrated that preparing $\ket{W_+}$ is consistently $13\%$--$18\%$ faster than preparing the permutationally symmetric state $\ket{W_3}$. Finally, the hardware trade-off associated with enforcing vanishing endpoint controls [$B(0) = B(T) = 0$] was quantified, showing that mandatory turn-on and turn-off ramps increase $JT_{\min}$ by $9.1\%$ to $25.4\%$ as $S_{\max}/J^2$ decreases from $10$ to $1.0$.

Experimental realization of the proposed state-preparation scheme in a physical platform with $XX$-type coupling between adjacent qubits is keenly anticipated.

\appendix
\section{Chirality-based quantum speed limits} \label{QSLchirality}

In this Appendix, analytical quantum-speed-limit (QSL) lower bounds  
on the preparation time $T$ of the target state $\ket{W_+}$ are derived 
directly from the dynamical equation governing scalar chirality generation.
Their structure is then compared with the exact Pontryagin optimal-control results.

\subsection{Speed limit from the operator-norm inequality}

For a closed quantum system governed by a Hamiltonian $H_{\mathrm{sub}}(t)$ and a time-independent observable $\mathcal{X}$, the Ehrenfest theorem~\cite{SakuraiBOOK:94} yields ($\hbar=1$)
\begin{equation}
\frac{d}{dt}\langle \chi\rangle_t = -i\langle [\mathcal{X},H_{\mathrm{sub}}(t)]\rangle \:.
\end{equation}
Applying the operator-norm inequality~\cite{ReedSimonBOOK:80} $|\langle \psi|\mathcal{O}|\psi\rangle| \leq \|\mathcal{O}\|$, valid for any normalized state $|\psi\rangle$ and bounded operator $\mathcal{O}$, gives the state-independent bound
\begin{equation} \label{EhrenfestIneq}
\left|\frac{d}{dt}\langle\chi\rangle_t\right| \leq \|[\mathcal{X},H_{\mathrm{sub}}(t)]\| \:.
\end{equation}
Substituting the projected single-excitation Hamiltonian $H_{\mathrm{sub}}(t) = H_0 + B(t)V_1$ of Eq.~\eqref{MatrixFormHam} and applying the triangle inequality yields
\begin{equation} \label{derivchibound}
\left|\frac{d}{dt}\langle\chi\rangle_t\right| \leq \|[H_0,\mathcal{X}]\| + |B(t)|\,\|[V_1,\mathcal{X}]\| \equiv \Gamma_0 + \Gamma_1 |B(t)| \:,
\end{equation}
where $\Gamma_0$ and $\Gamma_1$ are model-dependent constants. Because steering $\ket{100}\to\ket{W_+}$ requires $\langle\chi\rangle_{t=0}=0$ and $\langle\chi\rangle_{t=T}=1$, integrating Eq.~\eqref{derivchibound} over $t\in[0,T]$ immediately yields an integral constraint on the pulse area:
\begin{equation} \label{eqC0C1}
1 \leq \Gamma_0 T + \Gamma_1 \int_{0}^{T}|B(t)|\,dt \:.
\end{equation}

Using the explicit $3\times 3$ matrices $H_0$ and $V_1$ from Eq.~\eqref{MatrixFormHam} together with $\mathcal{X}$ from Eq.~\eqref{matrixP}, a direct calculation gives
\begin{equation}\label{commHtchi}
i[H_{\mathrm{sub}}(t),\mathcal{X}] = -\frac{2}{\sqrt{3}}\left[J\,\mathcal{D} + B(t)\,\mathcal{Q}\right] \:,
\end{equation}
where
\begin{equation}
\mathcal{D} = \begin{pmatrix}
2 & -1 & 0 \\ 
-1 & 0 & 1 \\ 
0 & 1 & -2
\end{pmatrix}\:,\quad
\mathcal{Q} = \begin{pmatrix}
0 & -1 & 1 \\ 
-1 & 0 & 0 \\ 
1 & 0 & 0
\end{pmatrix}\:.
\end{equation}
The eigenvalues of $\mathcal{D}$ are $0$ and $\pm\sqrt{6}$, so $\|\mathcal{D}\|=\sqrt{6}$; similarly, the eigenvalues of $\mathcal{Q}$ are $0$ and $\pm\sqrt{2}$, giving $\|\mathcal{Q}\|=\sqrt{2}$. Combining these norms with Eq.~\eqref{commHtchi} yields
\begin{equation}
\Gamma_0 = 2\sqrt{2}\,J\:, \qquad \Gamma_1 = 2\sqrt{\frac{2}{3}} \:,
\end{equation}
so that Eq.~\eqref{eqC0C1} becomes
\begin{equation} \label{eqBoundChirality}
1 \leq 2\sqrt{2}\,JT + 2\sqrt{\frac{2}{3}}\int_{0}^{T}|B(t)|\,dt \:.
\end{equation}

\subsection{Explicit bounds under amplitude and slew-rate constraints}

Imposing $|B(t)|\leq B_{\mathrm{max}}$ together with $|\dot{B}(t)|\leq S_{\mathrm{max}}$ and vanishing boundary values $B(0)=B(T)=0$, the largest possible pulse area $\int_0^T |B(t)|\,dt$ for a fixed duration $T$ is achieved by a unipolar triangular or trapezoidal envelope, leading to two regimes:

\begin{enumerate}
\item \textit{Slew-limited regime ($T < 2B_{\mathrm{max}}/S_{\mathrm{max}}$):} The field cannot reach $\pm B_{\mathrm{max}}$, and the maximum-area admissible pulse is triangular with peak amplitude $S_{\mathrm{max}}T/2$, yielding $\int_0^T |B(t)|\,dt \leq S_{\mathrm{max}}T^2/4$. Inserting this into Eq.~\eqref{eqBoundChirality} gives the QSL bound
\begin{equation} \label{eq:qsl_slew}
T \geq \frac{3}{S_{\mathrm{max}}}\left(\sqrt{8J^2+\frac{2S_{\mathrm{max}}}{3}} - 2\sqrt{2}J\right) \:,
\end{equation}
which depends exclusively on $S_{\mathrm{max}}$ and is independent of $B_{\mathrm{max}}$.

\item \textit{Amplitude- and slew-limited regime ($T \geq 2B_{\mathrm{max}}/S_{\mathrm{max}}$):} The maximum-area pulse is a symmetric trapezoid $0 \to B_{\mathrm{max}} \to 0$ with ramp duration $t_r = B_{\mathrm{max}}/S_{\mathrm{max}}$, giving $\int_0^T |B(t)|\,dt \leq B_{\mathrm{max}}(T - B_{\mathrm{max}}/S_{\mathrm{max}})$. Substituting this into Eq.~\eqref{eqBoundChirality} yields
\begin{equation} \label{eq:qsl_trap}
T \geq \frac{1 + 2\sqrt{\frac{2}{3}}\,\frac{B_{\mathrm{max}}^2}{S_{\mathrm{max}}}}{2\left(\sqrt{2}J + \sqrt{\frac{2}{3}}\,B_{\mathrm{max}}\right)} \:.
\end{equation}
In the slew-unconstrained limit $S_{\mathrm{max}}\to\infty$, the ramp penalty in the numerator vanishes and Eq.~\eqref{eq:qsl_trap} reduces to
\begin{equation} \label{eq:qsl_amp}
T \geq \frac{1}{2\left(\sqrt{2}J + \sqrt{\frac{2}{3}}\,B_{\mathrm{max}}\right)} \:.
\end{equation}
\end{enumerate}

\subsection{Comparison with exact Pontryagin optimal-control results}

Although the operator-norm bounds~\eqref{eq:qsl_slew}--\eqref{eq:qsl_amp} are looser than the exact PMP minimum times $T_{\min}$ (since the state-independent norm $\|[V_1,\mathcal{X}]\|$ overestimates the instantaneous chirality-generation rate when population is localized at site $1$), they analytically capture three qualitative features of the exact PMP phase diagram in Sec.~\ref{ResDisc}: (i)~the complete independence of $T_{\min}$ from $B_{\mathrm{max}}$ in the slew-limited regime [Eq.~\eqref{eq:qsl_slew}, corresponding to Regime~IV in Fig.~\ref{fig:phase_diagram}]; (ii)~the additive $B_{\mathrm{max}}^2/S_{\mathrm{max}}$ ramp overhead induced by enforcing vanishing endpoints $B(0)=B(T)=0$ [Eq.~\eqref{eq:qsl_trap}, cf.\ Fig.~\ref{fig:endpoint_penalty}]; and (iii)~the crucial role of interaction locality: whereas Eq.~\eqref{eq:qsl_amp} vanishes formally as $B_{\mathrm{max}}\to\infty$, the true PMP minimum time saturates at a nonzero sub-Riemannian floor ($JT_{\min}\approx 1.45$, Fig.~\ref{fig:conventional_baseline}) because a local field on qubit~$1$ cannot generate tripartite entanglement without the finite inter-qubit hopping time governed by $J$.

\end{document}